\pdfoutput=1

\documentclass[preprint,review,12pt]{elsarticle}

\usepackage{amssymb}
\usepackage{amsmath}
\usepackage{amsthm}
\usepackage[numbers]{natbib}
\usepackage{xcolor}
\usepackage{graphicx}
\usepackage{caption}
\usepackage{subcaption}
\usepackage{tabularx}
\usepackage{float}
\usepackage{booktabs}
\usepackage{eurosym}
\DeclareUnicodeCharacter{20AC}{\euro}
\usepackage[a4paper, total={6.5in, 8in}]{geometry}
\usepackage{hyperref}

\graphicspath{{figures/}}

\newtheorem{lemma}{Lemma}
\newtheorem{proposition}{Proposition}

\theoremstyle{definition}

\theoremstyle{remark}

\theoremstyle{plain}
\DeclareMathOperator*{\argmax}{arg\,max}
\newcommand{\nn}{\mathbf{n}}
\newcommand{\Lzero}{\Lambda^{0}}
\newcommand{\Lbar}{\bar{\Lambda}}

\journal{European Journal of Operational Research}

\begin{document}

\begin{frontmatter}

\title{Strategic analysis of orbit use: a game-theoretic framework for orbital congestion}

\author[cs]{Adam Abdin\corref{cor1}}
\ead{adam.abdin@centralesupelec.fr}
\author[act]{Dario Izzo}
\author[act]{Giacomo Acciarini}
\author[act]{Harry Holt}
\cortext[cor1]{Corresponding author.}

\affiliation[cs]{organization={Department of Industrial Engineering, CentraleSup\'elec, Universit\'e Paris-Saclay}, city={Gif-sur-Yvette}, country={France}}
\affiliation[act]{organization={Advanced Concepts Team, European Space Research and Technology Centre (ESTEC)}, city={Noordwijk}, country={The Netherlands}}

\begin{abstract}
We develop a game-theoretic framework for the strategic analysis of orbital congestion in low Earth orbit, defined as the collision risk that operators impose on one another through their constellation deployments. Operators choose how many satellites to deploy in each orbital shell. Each operator's payoff depends on the deployments of all operators through conjunction rates, defined as the rates of close approaches within and between shells. We formulate the equilibrium conditions of the resulting game as a square mixed complementarity problem that accommodates any number of heterogeneous operators and their budget and capacity constraints. Conjunction rates, which vary with the shell population, are calibrated using a high-fidelity orbital-conjunction simulator, with standard errors and out-of-sample validation. We show that, under the proposed conjunction-rate function, payoffs reduce to those of a linear-quadratic potential game. Building on this structure, we establish the existence of an equilibrium, derive conditions on the conjunction rates under which it is unique, and determine which shells each operator occupies on a pair of crossing shells. We apply the framework to a catalogue of orbital shells with geometries corresponding to currently filed constellations. We compare the equilibrium with the allocation selected by a coordinating planner and identify the shells in which the welfare cost of uncoordinated deployment arises. We show that this cost increases with the number of operators. The framework can be used to evaluate the equilibrium, shell occupancy, and welfare of orbital deployments for any catalogue, including filed shells that have not yet been populated.
\end{abstract}


\end{frontmatter}

\section{Introduction}
\label{sec:intro}

Low Earth orbit (LEO) supports a growing share of satellite services, from broadband communications to Earth observation. Space-based systems now underpin more than half of the critical infrastructures and services most frequently designated in OECD countries \citep{oecd2023space}. In little more than a decade, access to this region has shifted from a handful of national programmes to competing commercial constellations. These constellations already comprise thousands of satellites and are licensed to deploy tens of thousands more. Filings with the International Telecommunication Union cover more than three hundred constellations, submitted by many countries on behalf of their operators \citep{falle2023million}.

As the satellite population grows, close approaches, or conjunctions, between satellites become increasingly frequent. Each conjunction must be assessed for collision risk, and when that risk is considered significant, the operator performs an avoidance manoeuvre. Such manoeuvres are now a routine part of operations, and the largest operator alone reported approximately fifty thousand over a six-month period \citep{spacex2024fcc}. Each manoeuvre consumes propellant and may interrupt service. Meanwhile, every close approach carries a residual collision risk, and debris resulting from a collision would endanger operations at that altitude for years \citep{kessler1978collision,boley2021megaconstellations}. These costs constrain the use of LEO, whose capacity to accommodate satellites is a finite resource shared by all operators.

This capacity is typically used without coordination, as each operator deploys its satellites to maximise its own profit, thereby increasing the conjunction burden borne by other operators. Because operators have little private incentive to account for this externality, deployments emerge from a non-cooperative game among self-interested actors, and the resulting allocation may deviate from the one that maximises welfare, which a planner coordinating all operators would choose. This deviation is particularly consequential because orbit lacks an authority that assigns orbits to constellations or an established mechanism for pricing the risks that one operator imposes on another \citep{oltrogge2020space,rao2020orbitaluse}. The magnitude of the deviation, and the orbits in which it arises, determine the value of coordinating orbit use. This information is necessary to design and evaluate the mechanisms that have been proposed, such as slotting architectures \citep{arnas2021slotting}, limits on the number of satellites in individual constellations or orbits \citep{falle2023million}, or orbital-use fees \citep{rao2020orbitaluse}. Here, we focus on congestion arising from conjunctions among active satellites and the associated costs borne by operators. We analyse deployment decisions, leaving the long-term accumulation of collision debris outside the model.

Strategic competition over a shared, congestible resource has been extensively studied in operations research and economics, including congestion on transportation networks \citep{colinibaldeschi2020selfish}, capacity allocation on communication networks \citep{johari2004efficiency,caragiannis2021efficiency}, congestion games with variable demands \citep{harks2016congestion}, the scheduling of shared infrastructure capacity \citep{jacquillat2022primary}, and competition in electricity markets \citep{gabriel2013complementarity,lecadre2020peer}. In these settings, the shared resource is built infrastructure with an established topology, and interactions among users are determined by the network design or inferred from flows observed on its links. In orbit, by contrast, no comparable infrastructure defines interactions among competing deployments. Constellations are deployed in orbital shells, sets of circular orbits at a common altitude and inclination, and shells serve as the unit for planning, licensing, and coordination proposals \citep{arnas2021slotting}. Conjunctions occur both among satellites within a shell and between shells that cross at nearly the same altitude but have different inclinations. Interactions among operators therefore depend on how they deploy their satellites across shells and on the resulting patterns of proximity, which can be determined from orbital dynamics. Because these dynamics are known with high accuracy, interactions can be computed for any configuration under consideration, including those not currently in the observational record.

A strategic analysis of orbit use must therefore determine how competing operators deploy their fleets across shells and which shells they share. It must also assess the magnitude of the gap between decentralised and coordinated allocations, identify the shells in which the gap arises, and examine how it changes as the number of operators increases. The answers determine how much economic value the shared capacity of LEO yields to its users, and how that value is preserved as more operators deploy, which are central concerns of the economics and the sustainability of orbit use \citep{rao2020orbitaluse,oecd2023space}. Answering these questions requires an equilibrium analysis in which deployment across shells is a strategic choice and the conjunction costs operators impose on one another are quantified based on the geometry of the shells they occupy, both within a shell and between crossing shells. Existing models of strategic interaction among operators often represent orbit as a single region or assign each operator a single shell, with the interaction among operators specified by assumption \citep{bernhard2023large,guyot2023oligopoly}. In contrast, models that account for multiple shells take constellation deployment as given \citep{rao2023opus}. As a result, existing models do not capture the strategic choice of deployment across shells or quantify how coordination affects allocations across shells.

In this paper, we propose a novel game-theoretic framework for the strategic analysis of orbit use, in which competing operators deploy satellites across a catalogue of orbital shells. The equilibrium conditions are formulated as a square mixed complementarity problem for any number of heterogeneous operators. We develop a surrogate model of the conjunction process, a conjunction-rate function calibrated on \texttt{cascade}, a high-fidelity orbital-conjunction simulator developed by the European Space Agency's Advanced Concepts Team \citep{cascade2023}. Under this surrogate, the game is equivalent to a linear-quadratic potential game, and we use this equivalence to prove that an equilibrium exists, to derive conditions on the conjunction rates under which it is unique, and to determine the shells each operator occupies. To our knowledge, this is the first equilibrium framework of orbit use in which the deployment decisions of competing operators across a catalogue of shells are modelled together with the conjunctions among their satellites, both within each shell and between crossing shells. With this framework, the equilibrium, the occupancy of each shell, and the welfare cost of uncoordinated deployment can be evaluated for any catalogue, including orbital shells not yet populated.

\subsection{Related literature}
\label{sec:literature}

The use of Earth orbit as a congestible common resource has been studied in economics and in operations research. In economics, congestion and debris are modelled as an externality among launching firms. \citet{adilov2015orbit} show that firms launch more satellites than is socially optimal and characterise the taxes that would internalise the externality. \citet{rouillon2020physico} combines a physical model of collision risk in LEO with an economic model of launches. The study compares outcomes under open access, in which firms launch as long as it is profitable, with the optimal management of the orbit. \citet{rao2020orbitaluse} estimate that orbital-use fees, annual charges per satellite in orbit, would substantially raise the long-run value of the space industry. \citet{rao2025economics} show that open access can lead to runaway debris growth, and that active satellites impose collision costs on one another even when debris is negligible. \citet{guyot2023sustainable} compare the long-run state of orbit under open access with the socially optimal state, and identify economic instruments that achieve the social optimum. These models represent the orbit as a single region or shell, either open-access or managed by a planner.

In operations research, space operations have mostly been formulated as design, scheduling and mission-planning problems for a single decision maker \citep{fliege2012operations,hoskins2017satellite,valicka2019mixed,cerf2017optimal,ferrari2025satellite,nikitits2026risk}. Among strategic models of orbit use, \citet{beal2020taxing} formulate a static game in which agents choose numbers of satellites in a single orbital region, and compare a tax on launches under non-cooperative and cooperative play. \citet{bernhard2023large} study a dynamic game between two constellations at approximately the same altitude, in which the cost of avoidance manoeuvres between the two fleets is proportional to the product of their sizes, with a coefficient set by assumption, and find that the gain from coordination may be small. The work most closely related to ours is that of \citet{guyot2023oligopoly}, who quantify the welfare cost of competition between two broadband constellations. In their model, each operator chooses the altitude of a single shell and the size of its constellation before competing in prices. \citet{doyle2026orbital} models oligopoly competition among satellite broadband providers. Games of active debris removal, in which space actors choose how many objects to remove and the payoffs are computed with an orbital simulator, are studied by \citet{klima2016space,klima2018space}, who propose fitting a parametrised game to the simulated payoffs to reduce the computational burden of such analyses. In these games, orbital space is represented as a single region, a single shell per operator, or an aggregate stock, and collision interactions are specified as part of the model. A recent review of the field accordingly calls for models in which altitude, inclination and the number of satellites are strategic decisions of competing firms \citep{bongers2026economics}.

The orbital environment itself has been studied extensively in the space sciences. \citet{kessler1978collision} identified the collisional cascade that motivates concern over orbital crowding, a concern that the deployment of large constellations has sharpened \citep{boley2021megaconstellations}. Debris indices and capacity indicators have since been developed to quantify the environmental burden of deployments and to compare mitigation strategies \citep{letizia2019debris}. Integrated assessment models couple such environmental models with economic behaviour. \citet{rao2023opus} link an orbital-debris propagator covering many altitude shells to a model of launch decisions. Small operators launch under open access as long as launch remains profitable, while the deployment of large constellations is treated as an input. \citet{torres2025dise} embed aggregate debris dynamics in a growth model with a damage function. In both bodies of work, the deployment of constellations is an exogenous scenario or the outcome of open access, and the decisions of competing operators are not modelled.

On the methodological side, our analysis of the game draws on the theory of potential games \citep{monderer1996potential} and games on networks. For games whose payoffs are linear-quadratic in the actions and have an interaction matrix, the existence and uniqueness of an equilibrium are characterised by the eigenvalues of that matrix \citep{ballester2006whos,bramoulle2014strategic,parise2019variational}. In that theory, the interaction matrix is given in advance, whereas in our framework it is an output of the calibration.

\subsection{Contributions}
\label{sec:contributions}

The contributions of this paper are as follows.
\begin{itemize}
\item We develop a game-theoretic model of orbit use in which competing operators allocate their satellites across a catalogue of orbital shells, with conjunctions within each shell and between crossing shells. We formulate its equilibrium conditions as a square mixed complementarity problem for any number of heterogeneous operators.
\item We propose a surrogate model of the conjunction process, a conjunction-rate function calibrated on a high-fidelity orbital-conjunction simulator. We validate it on simulations held out of the calibration and at the computed allocations.
\item We show that, under this surrogate, the game is equivalent to a linear-quadratic potential game. On this basis, we establish the existence of an equilibrium, derive conditions for its uniqueness and characterise which shells each operator occupies.
\item We apply the framework to a catalogue of six orbital shells at the geometries of currently filed constellations, chosen so that one pair of crossing shells is strongly coupled and the other is not, with isolated shells as a reference. We compare the equilibrium with the coordinated allocation and locate the welfare loss and the transfer that coordination would require. We also determine how the occupancy of crossing shells depends on the operators' margins and how the loss changes with the number of operators.
\end{itemize}

\section{The orbital congestion game}
\label{sec:framework}

We consider a set of operators $\mathcal A$ that deploy satellites in LEO across a catalogue of orbital shells indexed by $\mathcal K$. Operator $a$ selects the number of satellites, $n_{ak}$, to place in each shell $k$, earning revenue from each satellite while incurring launch and operating costs. Satellites belonging to the same or different operators may experience close approaches, or conjunctions, each of which imposes a cost on the operator of every satellite involved. These costs include screening efforts, any collision-avoidance manoeuvre required by a conjunction, which consumes propellant and interrupts service, and the residual risk of collision. Each operator bears the costs of conjunctions involving its own satellites. However, its deployment also increases the number of conjunctions with other operators' satellites, both in the shells it occupies and in those it crosses. The resulting costs are borne by those other operators and constitute a congestion externality. We analyse the resulting game by comparing two allocations, the non-cooperative equilibrium reached when operators act independently and the coordinated allocation selected by a planner. The coordinated allocation serves as a benchmark for assessing the efficiency of the equilibrium.

\subsection{Operators, shells, and payoffs}
\label{sec:primitives}

Let $\mathcal A$ denote the set of operators and $\mathcal K=\{1,\dots,K\}$ the catalogue of orbital shells. A shell comprises a set of circular orbits at a common altitude and inclination, within which the right ascension of the ascending node (RAAN) and the phase of each satellite remain unrestricted. These parameters are determined by the operator's constellation design. The shell serves as the unit over which an operator makes deployment decisions. Operator $a\in\mathcal A$ deploys $n_{ak}\ge 0$ satellites in shell $k$, represented by the vector $n_a=(n_{ak})_{k\in\mathcal K}\in\mathbb R_+^{K}$. Summing across operators yields the population $n_k=\sum_{b\in\mathcal A}n_{bk}$ of shell $k$, while the complete deployment profile is given by $\nn=(n_a)_{a\in\mathcal A}$. We treat $n_{ak}$ as a continuous variable because rounding an equilibrium deployment to integers changes each payoff by a term of relative order at most $1/n_k$, which is negligible for populations of hundreds of satellites per shell.

Operator $a$ generates revenue from its own satellites and bears the costs associated with the conjunctions they incur. On shell $k$, each satellite generates gross revenue $r_{ak}$ and incurs an annualised cost $c_{ak}$, resulting in a net margin of $m_{ak}=r_{ak}-c_{ak}$. Because the operator serves a finite market, its marginal revenue on the shell declines as its fleet there expands. Accordingly, the value derived from shell $k$ takes the concave form
\begin{equation}
\label{eq:value}
V_{ak}(n_{ak})=m_{ak}\,n_{ak}-\tfrac12\,\gamma_{ak}\,n_{ak}^2,
\qquad \gamma_{ak}\ge 0 .
\end{equation}
The demand-saturation coefficient $\gamma_{ak}\ge 0$ determines the rate at which marginal revenue declines.

This specification, in which the value \eqref{eq:value} depends solely on operator $a$'s own deployment, represents differentiated services, with each operator serving its own market. In a single shared market, revenue would decline as the total fleet on the shell increased, and operators would interact through both demand and conjunctions. We adopt differentiated services because, in this setting, conjunctions are the sole source of interaction, so that the gap between the equilibrium and the coordinated allocation can be attributed to the conjunction externality. A limiting case occurs when $\gamma_{ak}=0$ and demand is unsaturated, such that marginal revenue is constant and the conjunction cost is the only component of the payoff that constrains deployment. We refer to this case as the congestion-only benchmark.

An operator's conjunction cost depends on the rate at which satellites encounter one another, which varies with the geometry of the shells and their respective populations. We represent these rates in a conjunction-rate matrix, $\Lambda=(\Lambda_{kk'})$, whose entry $\Lambda_{kk'}(n_k,n_{k'})$ denotes the expected number of conjunctions per year between a satellite on shell $k$ and a satellite on shell $k'$, given populations $n_k$ and $n_{k'}$. For each pair of shells, the map $(n_k,n_{k'})\mapsto\Lambda_{kk'}(n_k,n_{k'})$ defines the conjunction-rate function, which we calibrate using simulations. The matrix is symmetric. The $n_{ak}$ satellites that operator $a$ places on shell $k$ experience $\Lambda_{kk'}(n_k,n_{k'})\,n_{ak}\,n_{k'}$ conjunctions per year with satellites on shell $k'$. Operator $a$'s payoff is, therefore, the private value of its satellites, minus a cost $\kappa_a$ for each of its satellites involved in a conjunction
\begin{equation}
\label{eq:payoff}
\Pi_a(\nn)=\sum_{k\in\mathcal K}V_{ak}(n_{ak})
-\kappa_a\sum_{k,k'\in\mathcal K}\Lambda_{kk'}(n_k,n_{k'})\,n_{ak}\,n_{k'} .
\end{equation}

In \eqref{eq:payoff}, a conjunction is counted once for each satellite of the operator involved. Accordingly, a conjunction between satellites belonging to two different operators is included in each operator's conjunction cost.\footnote{Within a shell a satellite meets $n_k-1$ others, and the use of $n_k$ in \eqref{eq:payoff} is an approximation of relative order $1/n_k$.} The model is static, so the conjunction cost is incurred in the year of operation, and the accumulation of debris over subsequent decades is not represented. If the off-diagonal entries of $\Lambda$ vanish, the game separates across shells, although operators within each shell continue to compete through the shell's population, $n_k$.

Operator $a$ selects its deployment $n_a$ from a closed, convex feasible set $X_a\subseteq\mathbb R_+^{K}$, defined by its budget $\sum_k c_{ak}\,n_{ak}\le B_a$ and any per-shell capacity constraints, collectively expressed as $g_a(n_a)\le 0$, where $g_a$ is affine. Because these constraints involve only operator $a$'s own deployment, the joint feasible set is the product $X=\prod_{a\in\mathcal A}X_a$.

Finally, total surplus is defined as the sum of the operators' payoffs,
\begin{equation}
\label{eq:welfare}
W(\nn)=\sum_{a\in\mathcal A}\Pi_a(\nn) .
\end{equation}
When the conjunction costs are equal, such that $\kappa_a=\kappa$, total surplus is given by $\sum_{a,k}V_{ak}(n_{ak})-\kappa\sum_{k,k'}\Lambda_{kk'}\,n_k\,n_{k'}$, the aggregate value of the fleets minus the conjunction costs they generate.

\subsection{Equilibrium and the coordinated allocation}
\label{sec:threeproblems}

Each operator independently chooses its deployment to maximise its own payoff, taking the other operators' deployments as given. It counts only the conjunction cost that falls on its own fleet, and leaves the cost it imposes on others unpriced. A profile $\nn^\star\in X$ is a Nash equilibrium when no operator can raise its payoff by a unilateral deviation,
\begin{equation}
\label{eq:nash}
n_a^\star\in\argmax_{n_a\in X_a}\Pi_a(n_a,n_{-a}^\star)
\qquad\text{for every }a\in\mathcal A .
\end{equation}
An equilibrium satisfies the first-order (Karush-Kuhn-Tucker) conditions of all the operators' problems in \eqref{eq:nash} at once. Writing $\mu_a$ for the multipliers on the constraints $g_a(n_a)\le 0$, these conditions are
\begin{equation}
\label{eq:mcp}
0\le n_{ak}^\star\;\perp\;
-\frac{\partial\Pi_a}{\partial n_{ak}}(\nn^\star)
+\mu_a^{\!\top}\frac{\partial g_a}{\partial n_{ak}}\ge 0,
\qquad
0\le\mu_a\;\perp\;-g_a(n_a^\star)\ge 0 ,
\end{equation}
for every $a$ and $k$. Stacking these conditions across operators, we pose the equilibrium problem as a square mixed complementarity problem in the deployments and the multipliers, for any number of operators and any constraints of the form $g_a\le 0$. These conditions are necessary in general, and sufficient when each $\Pi_a$ is concave in $n_a$.

In contrast, the coordinated allocation is the allocation that a single planner would select. By controlling every fleet and maximising total surplus \eqref{eq:welfare}, the planner solves
\begin{equation}
\label{eq:social}
\nn^{o}\in\argmax_{\nn\in X}W(\nn) .
\end{equation}
The planner internalises the costs that one operator's satellites impose on another. The gap $W(\nn^{o})-W(\nn^\star)\ge 0$ represents the welfare cost of decentralised operation and is reported as a share of $W(\nn^{o})$.

\subsection{Hypotheses on the conjunction cost}
\label{sec:requirements}

The payoff in \eqref{eq:payoff}, particularly the form assumed for the conjunction cost, is based on three hypotheses regarding the conjunction process. First, the number of conjunctions is assumed to decompose into per-pair rates, each of which depends only on the populations of the corresponding pair of shells. Accordingly, operator $a$'s conjunction cost is expressed as a sum over pairs of shells. Second, each rate is assumed to depend only on the total population of each shell, irrespective of how that population is divided among operators. Consequently, the conjunction-rate matrix $\Lambda$ has no operator index. Third, the conjunction-rate matrix $\Lambda$, calibrated using a finite set of simulations, is assumed to predict the number of conjunctions for deployment profiles outside the calibration set, including those at which the equilibria and coordinated allocations lie. These hypotheses are evaluated in the validation presented in Section~\ref{sec:validation}.

The second hypothesis follows from treating the satellites of a shell as uncoordinated in phase. The orbital planes follow the layout of the operators' Walker designs, but the position of each satellite along its orbit is not coordinated with that of any other satellite, including those of the same operator, as in kinetic and source-sink models of the orbital environment \citep{kessler1978collision,liou2006collision,dambrosio2023novel}. An operator that maintains the phasing of its constellation can instead avoid conjunctions within its own fleet by design, as discussed in \ref{app:walker}.
Maintaining the phasing would make the rates within a shell depend on each operator's constellation design and station-keeping,\footnote{A placement that preserves the Walker pattern on average might exist (depending on the perturbations) and can be obtained by defining the pattern in mean rather than osculating elements. Otherwise, the pattern can be maintained by station-keeping, at an operational cost.} and hence give $\Lambda$ an operator index. We therefore adopt the uncoordinated description, use the number of satellites on each shell as the game's decision variable, and leave the maintenance of constellation designs in these contexts to future work.

\section{Calibrating the conjunction-rate matrix}
\label{sec:cascade}

Through the conjunction-rate matrix $\Lambda(\cdot, \cdot)$ in the payoff \eqref{eq:payoff}, each operator's conjunction cost depends on the deployments of the other operators. The rates in this matrix are determined by the orbital dynamics of the LEO environment, for which no closed-form solution is available. The equilibria and coordinated allocation are computed using derivatives of the payoff. The conjunction-rate function therefore serves as a surrogate model of the conjunction process, providing a compact analytical representation of the dynamics within the game. It must be differentiable in the populations and reproduce the numbers of simulated conjunctions at the operators' deployments, as errors in the fitted rates propagate to every equilibrium and welfare measure.

We calibrate this surrogate against conjunctions simulated with \texttt{cascade} \citep{cascade2023}. \texttt{cascade} propagates every satellite of large populations with the high-order Taylor integrator \texttt{heyoka} \citep{biscani2021heyoka}, under a force model for LEO that includes the principal terms of the geopotential and thermospheric drag. It integrates the full nonlinear equations of motion of each object and detects, over each integration interval, every close approach below the conjunction threshold \citep{biscani2022reliable}. 

In contrast, statistical models estimate encounters without resolving close approaches along individual trajectories. Cube-based methods \citep{liou2006collision,jang2025monte} discretise orbital space into cells and estimate collision probabilities by treating the objects within each cell as a uniformly distributed gas. Source--sink models such as MOCAT-SSEM \citep{dambrosio2023novel} evolve aggregate populations across altitude shells through coupled nonlinear ordinary differential equations, with collision rates estimated using kinetic-theory approximations. These approaches cannot directly determine how the orbital-plane layout and shell-crossing geometry affect close approaches. We therefore use the conjunctions detected along individual trajectories by \texttt{cascade} as the reference for calibrating the surrogate, including a finite-population correction proportional to $1/n_k$.

\subsection{Calibration procedure}
\label{sec:interface}

Given a catalogue of orbital shells, we populate each shell with a specified number of satellites, which represent the combined deployments of all operators. We then propagate the population over a horizon $T$ under the force model of Section~\ref{sec:calibration}, and we record every close approach within a threshold $\delta_c$, tagged by the pair of shells in which it occurs. The propagation includes no avoidance manoeuvres, so each recorded close approach is an event that may trigger a manoeuvre, and the cost of the manoeuvres is part of the per-conjunction cost $\kappa_a$. Dividing the number of recorded conjunctions by the number of satellite pairs and by the propagation time yields each entry of $\Lambda$ as an empirical rate,
\begin{equation}
\label{eq:estimator}
\widehat\Lambda_{kk'}=\frac{C_{kk'}}{P_{kk'}\,T},
\qquad
P_{kk'}=n_k\,n_{k'}\quad(k'\neq k),
\qquad
P_{kk}=\tfrac12\,n_k(n_k-1),
\end{equation}
where $C_{kk'}$ is the number of conjunctions recorded between shells $k$ and $k'$ over the time horizon, and $T$ is expressed in years, the unit in which revenues, costs and conjunction costs are stated. We call the diagonal entry $\widehat\Lambda_{kk}$, the rate between two satellites of shell $k$, the own-rate of shell $k$. The off-diagonal entry $\widehat\Lambda_{kk'}$, the rate between a satellite of shell $k$ and one of shell $k'$, is the cross-rate of shells $k$ and $k'$.

To quantify sampling uncertainty, each configuration is replicated across independent simulation runs, and each rate \eqref{eq:estimator} is reported with its standard error across those runs. We vary the shell populations to characterise how each rate changes with population, then fit the parameters of the conjunction-rate function $\Lambda_{kk'}(n_k,n_{k'})$ using weighted least squares. The calibration produces the fitted conjunction-rate function for every pair of shells, the standard errors of its coefficients, and the population range over which the fit is anchored. The fitted function is specific to the calibrated catalogue, while the procedure is applicable to any catalogue.

\subsection{The catalogue}
\label{sec:catalogue}

\begin{figure}[htbp]
\centering
\begin{subfigure}[b]{0.49\linewidth}\includegraphics[width=\linewidth]{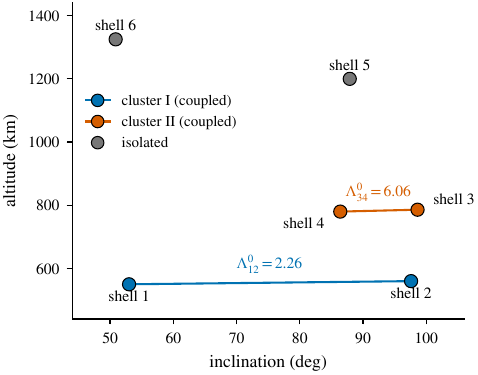}\caption{}\end{subfigure}\hfill
\begin{subfigure}[b]{0.49\linewidth}\includegraphics[width=\linewidth]{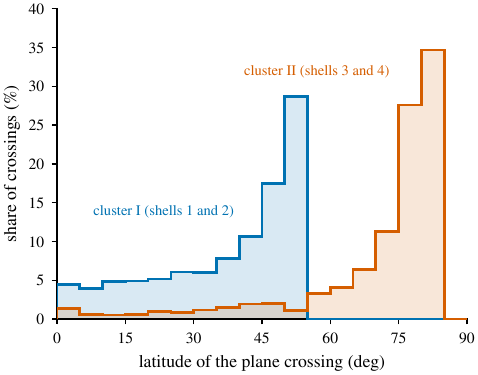}\caption{}\end{subfigure}
\caption{The catalogue. (a) Shells in the inclination-altitude plane, with the cross-rates of the coupled pairs in conjunctions (close approaches) per satellite pair per year. (b) Latitude of the crossings between the orbital planes of each cluster, over the calibration designs at 240 satellites per shell.}
\label{fig:catalogue}
\end{figure}

The catalogue to which we apply this procedure comprises six circular shells at the altitudes and inclinations of currently filed constellations (Table~\ref{tab:calib}, mapped in Figure~\ref{fig:catalogue}). Two shells are coupled when their orbits cross and their altitudes are close enough for their satellites to approach within $\delta_c$. The catalogue is designed to include two pairs of crossing shells whose crossing geometries result in one pair being strongly coupled and the other weakly coupled, together with two isolated shells for reference.\footnote{A pair of crossing shells is strongly coupled when its cross-rate exceeds the geometric mean of its own-rates, so that conjunctions between its two shells are more frequent than those within them.} The isolated shells are separated in altitude from all other shells by more than the conjunction threshold and therefore have zero cross-rates.

\begin{figure}[htbp]
\centering
\begin{subfigure}[b]{0.34\linewidth}\centering\includegraphics[width=\linewidth]{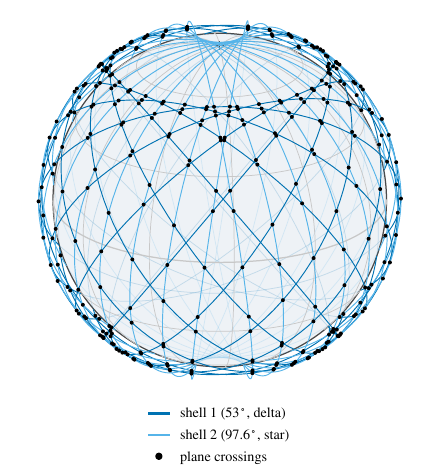}\caption{}\end{subfigure}\hspace{0.08\linewidth}
\begin{subfigure}[b]{0.34\linewidth}\centering\includegraphics[width=\linewidth]{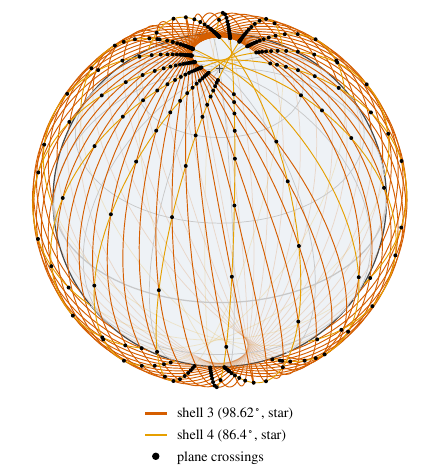}\caption{}\end{subfigure}
\vspace{4pt}
\caption{Orbital planes of clusters~I (a) and~II (b) in one calibration run at 240 satellites per shell, with their crossings on the visible hemisphere.}
\label{fig:globes}
\end{figure}

Shells~1 and~2 constitute cluster~I, comprising a mid-inclination shell and a near-polar shell that cross at altitudes of 550 and 560 km. Shells~3 and~4 constitute cluster~II, located near 780 km, and consist of two near-polar shells whose orbits converge at high latitudes. Within each cluster, conjunctions between the two shells occur where their orbits cross. The cross-rate is lower in cluster~I than in cluster~II (Table~\ref{tab:calib}). The orbital planes in cluster~I intersect at latitudes extending up to the inclination of shell~1, whereas those in cluster~II intersect predominantly at high latitudes (Figures~\ref{fig:catalogue}b and~\ref{fig:globes}).

\subsection{Calibration results}
\label{sec:calibration}

\begin{figure}[htbp]
\centering
\begin{subfigure}[b]{0.34\linewidth}\centering\includegraphics[width=\linewidth]{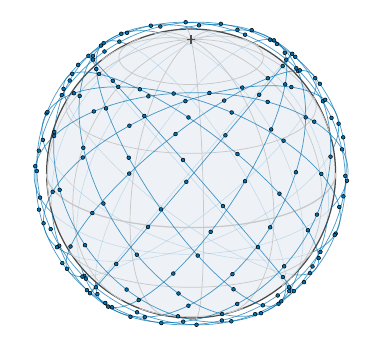}\caption{}\end{subfigure}\hspace{0.08\linewidth}
\begin{subfigure}[b]{0.34\linewidth}\centering\includegraphics[width=\linewidth]{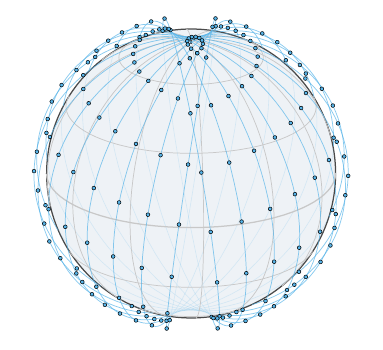}\caption{}\end{subfigure}
\vspace{4pt}
\caption{Initial Walker designs of one calibration run at 240 satellites per shell. (a) Delta design on shell~1, with planes over the full range of RAAN. (b) Star design on shell~2, with planes over half of that range.}
\label{fig:walker}
\end{figure}

For this catalogue, we run \texttt{cascade} with eight populations per shell, $n_k=60$, 120, 180, 240, 300, 480, 720, and 1200. All six shells are populated in each run, and 20 independent runs are conducted at each population. Because the decision variable of the game is the number of satellites on each shell, the rates are averaged over constellation designs. Accordingly, on each shell in each run, the satellites are initialised in a randomly selected Walker design \citep{walker1984satellite}, whose geometry is detailed in \ref{app:walker}. The number of planes, $p$, is drawn uniformly from 4 to 72, subject to the condition that the number of satellites per plane is even. The phasing factor, $f$, is drawn uniformly from the integers coprime to $p$, and a uniform perturbation of $\pm 0.01$~rad is added to the resulting phases. On the near-polar shells~2 to 5, every design is a Walker star, whose planes are spread over $180^\circ$ of RAAN, and this interval is the same for all designs on a given shell. On the inclined shells~1 and~6, every design is a Walker delta, whose planes are spread over the full $360^\circ$. The conjunctions between two crossing shells depend on the relative orientation of their orbital planes. Because the inclinations are fixed by the catalogue, this orientation is set by the difference between the RAANs of the two shells. Within each coupled pair, the difference between the RAANs of their first planes is evaluated over 20 evenly spaced values, one per run, and each population is thus averaged over their relative orientation. Figure~\ref{fig:walker} shows the two layouts.

In each run, the population is propagated for $T=1$~year under the $J_2$ and $C_{22},S_{22}$ terms of the geopotential, together with atmospheric drag calculated using an exponential fit to the NRLMSISE-00 density \citep{picone2002nrlmsise}, with a common drag term $B^\ast=10^{-4}$ applied to all satellites. The conjunction threshold is set to $\delta_c=10$~km, which falls within the operational screening range used to generate conjunction warnings \citep{narvet2017screening,newman2019cara}. Close approaches are recorded up to 15~km for the sensitivity analysis.

The satellites are propagated without station-keeping or manoeuvres, and are initialised with equal osculating elements. Because the short-period terms of $J_2$ vary with the argument of latitude, equal osculating elements correspond to different mean semi-major axes, and hence to slightly different mean motions, so the positions along the orbits become uncoordinated within days. The nodal precession rates differ considerably less, so the planes of each design largely keep their layout over the year. The calibrated rates are therefore those of shells whose orbital planes follow the Walker layouts of Figure~\ref{fig:walker} and whose satellites are uncoordinated in phase. The initial designs place no pair of satellites on intersecting trajectories (\ref{app:walker}), a property that holds only at injection.

\begin{figure}[htbp]
\centering
\begin{subfigure}[b]{0.29\linewidth}\includegraphics[width=\linewidth]{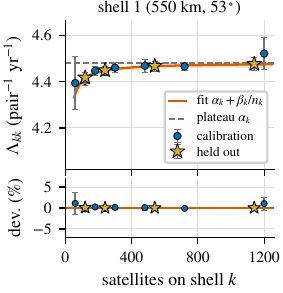}\caption{}\end{subfigure}\hfill
\begin{subfigure}[b]{0.29\linewidth}\includegraphics[width=\linewidth]{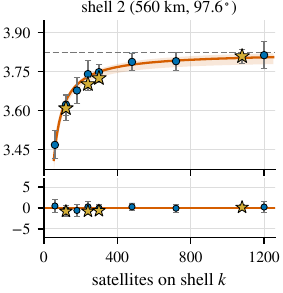}\caption{}\end{subfigure}\hfill
\begin{subfigure}[b]{0.29\linewidth}\includegraphics[width=\linewidth]{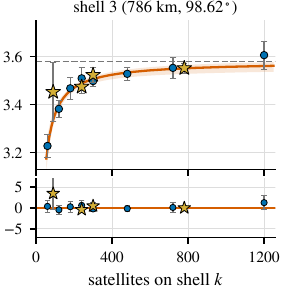}\caption{}\end{subfigure}\\[2pt]
\begin{subfigure}[b]{0.29\linewidth}\includegraphics[width=\linewidth]{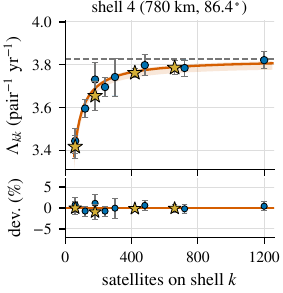}\caption{}\end{subfigure}\hfill
\begin{subfigure}[b]{0.29\linewidth}\includegraphics[width=\linewidth]{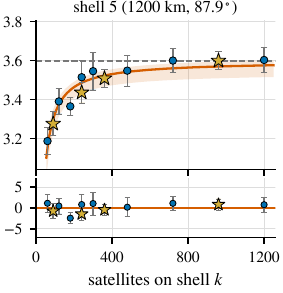}\caption{}\end{subfigure}\hfill
\begin{subfigure}[b]{0.29\linewidth}\includegraphics[width=\linewidth]{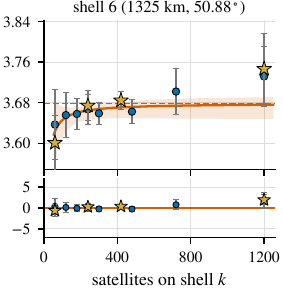}\caption{}\end{subfigure}\\[2pt]
\begin{subfigure}[b]{0.4\linewidth}\includegraphics[width=\linewidth]{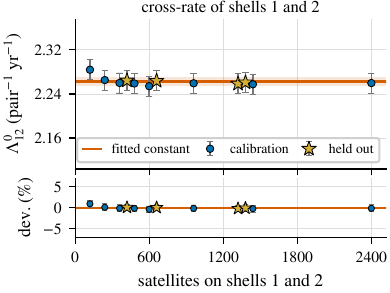}\caption{}\end{subfigure}\hfill
\begin{subfigure}[b]{0.4\linewidth}\includegraphics[width=\linewidth]{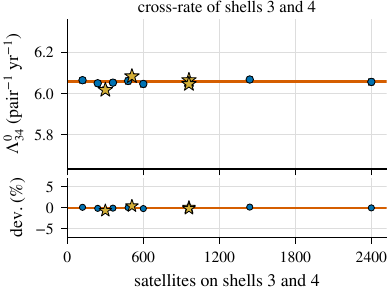}\caption{}\end{subfigure}
\caption{The calibrated rates. (a) to (f) Own-rates against the shell population, with the fitted conjunction-rate function and its 95 \% band, the plateau $\alpha_k$ (dashed) and the held-out populations (stars). (g) and (h) Cross-rates against the combined population of the cluster, with the fitted constant. The lower strips give the deviation from the fit in \%, and error bars are 95 \% intervals.}
\label{fig:envelope}
\end{figure}

The estimated own-rates increase with population and approach a plateau. When plotted against the inverse population, $1/n_k$, they are linear within the run-to-run uncertainty across all six shells. Accordingly, we fit each own-rate using the two-parameter conjunction-rate function
\begin{equation}
\label{eq:hybrid}
\Lambda_{kk}(n_k)=\alpha_k+\frac{\beta_k}{n_k},
\qquad
\alpha_k>0,\quad \beta_k\le 0,
\end{equation}
in which the intercept, $\alpha_k$, represents the asymptotic plateau rate and $\beta_k$ determines the departure from that plateau at low population.\footnote{Note that for $n_k<|\beta_k|/\alpha_k$, the fitted own-rate is negative, and the conjunction cost on shell $k$ becomes a subsidy. The term $\beta_k/n_k$ is an empirical correction fitted over the calibrated populations, and a negative rate has no physical meaning. The value $|\beta_k|/\alpha_k$ therefore marks a lower limit on the populations to which the fitted function applies. In the equilibria and coordinated allocations of the baseline instance, every occupied shell holds well above this limit.}  The fitted function reproduces the mean own-rate at every calibrated population to within 2.4 \% (Figure~\ref{fig:envelope}).

The plateau is consistent with the kinetic-theory description of encounters within a shell that is commonly used in analyses of the debris environment \citep{kessler1978collision,liou2006collision}. For satellites distributed uniformly over a shell of volume $V_k$, with mean relative speed $\langle v_{{\rm rel},k}\rangle$ and the circular encounter cross section $\pi\delta_c^2$ defined by the conjunction threshold, the expected number of conjunctions per satellite pair does not depend on the population, and the own-rate tends to the finite limit derived in \ref{app:kinetic},
\begin{equation}
\label{eq:kinetic}
\lim_{n_k\rightarrow\infty} \Lambda_{kk}(n_k) \simeq \frac{\pi\delta_c^2\left\langle v_{{\rm rel},k}\right\rangle}{V_k}.
\end{equation}
The kinetic limit \eqref{eq:kinetic} accounts for the existence of a finite plateau but does not determine the finite-population correction, which we model empirically as $\beta_k/n_k$ in Eq.~\eqref{eq:hybrid}.

In contrast to the own-rates, the cross-rates do not vary with population within the run-to-run uncertainty. Across the eight populations, the cross-rate of cluster~I varies by 0.41 \% and that of cluster~II by 0.12 \% (relative standard deviation), and we model them as constants,
\begin{equation}
\label{eq:cross}
\Lambda_{kk'}(n_k,n_{k'})=\Lzero_{kk'},
\qquad k\neq k'.
\end{equation}
A constant cross-rate is consistent with the kinetic description, since the overlap geometry and the relative-velocity distribution of two shells do not vary with their populations.

Collecting the plateau own-rates and the constant cross-rates into a single matrix, we define $\bar{\Lambda}$ as
\begin{equation}
\label{eq:plateau}
\bar{\Lambda}_{kk}=\alpha_k,
\qquad
\bar{\Lambda}_{kk'}=\Lzero_{kk'}
\quad (k\neq k'),
\end{equation}
and call it the plateau matrix, the matrix of conjunction rates of the catalogue in the limit of large populations. For the present catalogue, $\bar{\Lambda}$ is block diagonal, with a $2\times2$ block for each coupled pair and a scalar block for each isolated shell. Table~\ref{tab:calib} lists the fitted values. The only nonzero cross-rates are
$$
\Lzero_{12}=2.262,
\qquad
\Lzero_{34}=6.057,
$$
in conjunctions per satellite pair per year, so that, relative to the geometric mean of the own-rates in Table~\ref{tab:calib}, the coupling is strong in cluster~II and weak in cluster~I. In Figure~\ref{fig:envelope}, we show the fitted functions against the calibration points on every shell.\footnote{The standard errors of $\alpha_k$ and $\beta_k$ are taken across runs and include the variation between Walker designs. Those of the cross-rates are taken from the eight population means.} All of these fits are anchored over the population range from 60 to 1200 satellites per shell, the support of the fit.

\begin{table}[htbp]
\centering
\caption{The six-shell catalogue and its calibrated own-rates, in conjunctions per satellite pair per year, with standard errors in parentheses. The nonzero cross-rates are $\Lzero_{12}=2.262$ $(0.003)$ in cluster~I and $\Lzero_{34}=6.057$ $(0.003)$ in cluster~II.}
\label{tab:calib}
\begin{tabular}{ccccclr}
\toprule
shell & cluster & $h$ (km) & $i$ (deg) & design & \multicolumn{1}{c}{$\alpha_k$} & \multicolumn{1}{c}{$\beta_k$} \\
\midrule
1 & I        & 550  & 53.00 & delta & 4.481\ (0.008) & $-8.1$ (1.7) \\
2 & I        & 560  & 97.60 & star  & 3.824\ (0.011) & $-22.3$ (1.8) \\
3 & II       & 786  & 98.62 & star  & 3.579\ (0.010) & $-21.8$ (1.7) \\
4 & II       & 780  & 86.40 & star  & 3.826\ (0.012) & $-24.5$ (2.0) \\
5 & isolated & 1200 & 87.90 & star  & 3.599\ (0.018) & $-26.8$ (2.5) \\
6 & isolated & 1325 & 50.88 & delta & 3.679\ (0.010) & $-3.3$ (2.1) \\
\bottomrule
\end{tabular}
\end{table}

\subsection{Validation}
\label{sec:validation}

\begin{figure}[htbp]
\centering
\begin{subfigure}[b]{0.62\linewidth}\includegraphics[width=\linewidth]{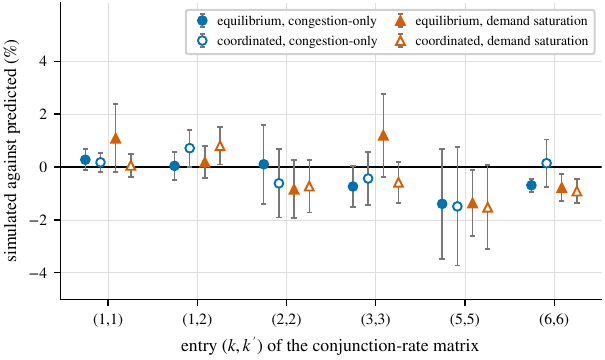}\caption{}\end{subfigure}\hfill
\begin{subfigure}[b]{0.36\linewidth}\includegraphics[width=\linewidth]{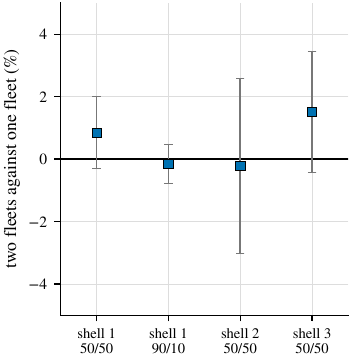}\caption{}\end{subfigure}
\caption{Validation of the conjunction-rate function. (a) Deviation of the simulated from the predicted number of conjunctions, in percent, for each populated pair of shells at the allocations of Section~\ref{sec:study}. (b) Number of conjunctions on a shell divided between two independently designed fleets, relative to a single fleet of the same total. Error bars are 95 \% intervals.}
\label{fig:validation}
\end{figure}

We test the three hypotheses of Section~\ref{sec:requirements} on simulations that were not used in the fit. For the first and third hypotheses, we simulate four out-of-sample sets of shell populations $(n_1,\dots,n_6)$, each across 20 independent runs. Within each set, populations differ across the six shells and between the two shells in each coupled pair. In these simulations, the own-rates differ from the fitted conjunction-rate function by an average of 0.61 \% and by no more than 3.5\%; the cross-rates differ by no more than 0.7\%; and the total number of conjunctions in each set differs by no more than 0.8 \% (Figure~\ref{fig:envelope}). We also simulate the four equilibrium and coordinated allocations described in Section~\ref{sec:study} under both constant and saturating revenues, each over 20 independent runs.\footnote{The shell totals of these allocations were rounded to multiples of twenty satellites.} For every populated pair of shells $(k,k')$, the number of conjunctions is predicted to within 1.5 \%, and the total is predicted to within 0.4 \% (Figure~\ref{fig:validation}a).

For the second hypothesis, we split a shell of 240 satellites between two fleets representing two operators, with each fleet placed in its own Walker design and, on the near-polar shells, with the planes of both fleets spanning the same range of RAAN. An operator joining an occupied near-polar shell chooses this orientation, since planes spanning opposite ranges carry satellites in opposite directions on nearly the same orbits. We compare the number of conjunctions on the divided shell with the number for a single fleet of the same total size. We divide inclined shell~1 evenly and in a 90-to-10 proportion, and divide near-polar shells~2 and~3 evenly. Each case is simulated in 20 independent runs. In every case, the number of conjunctions on the divided shell differs from that of the single fleet by no more than 1.5 \%, and the 95 \% confidence interval for the difference contains zero (Figure~\ref{fig:validation}b).

\section{Structural properties of the calibrated game}
\label{sec:structure}

In this section, we demonstrate that an equilibrium always exists, and that its uniqueness and the shells occupied by each operator depend on the conjunction rates of the crossing shells and on the operators' margins. When the equilibrium is unique, the model gives a single prediction of each operator's deployments for given margins and conjunction rates, so the effect of changes in these inputs, such as a per-satellite fee, can be evaluated unambiguously. When several equilibria exist, the deployments also depend on which equilibrium the operators reach. The occupancy results, in turn, determine whether operators share crossing shells and, hence, whether their satellites incur conjunctions with one another. The own-rates saturate toward a plateau according to the conjunction-rate function \eqref{eq:hybrid}. The cross-rates are constant \eqref{eq:cross}, and their zeros are fixed by geometry. Consequently, the plateau matrix $\Lbar$ in \eqref{eq:plateau} is symmetric, has nonnegative entries and a positive diagonal, and is block diagonal. Each coupled block contains two shells. We develop the results for this class of plateau matrices and give the proofs in \ref{app:proofs}.

For a general population-dependent own-rate $\Lambda_{kk}(n_k)$, the payoff \eqref{eq:payoff} need not be quadratic in the deployments, so known conditions for the existence and uniqueness of equilibria in linear-quadratic games do not apply directly \citep{ballester2006whos,bramoulle2014strategic}.

In Lemma~\ref{lem:reduction}, we show that, under the fitted conjunction-rate function, the game is exactly equivalent at every population to a bilinear game with the constant interaction matrix $\Lbar$ and margins increased by a constant. Consequently, the existence and uniqueness results for the linear-quadratic class apply to the calibrated game, with the relevant conditions evaluated on $\Lbar$.

\begin{lemma}[Equivalent bilinear game]
\label{lem:reduction}
For every profile $\nn$ with $n_k > 0$ for all $k \in \mathcal K$, the payoff \eqref{eq:payoff} equals the payoff of a bilinear game with constant interaction matrix $\Lbar$,
\begin{equation}
\label{eq:reduced}
\Pi_a(\nn) = \sum_{k \in \mathcal K}
  \Big( \tilde m_{ak}\, n_{ak} - \tfrac12\, \gamma_{ak}\, n_{ak}^2 \Big)
  - \kappa_a \sum_{k,k' \in \mathcal K} \Lbar_{kk'}\, n_{ak}\, n_{k'},
\end{equation}
with margins $\tilde m_{ak} = m_{ak} + \kappa_a\lvert\beta_k\rvert$ and the saturation coefficients $\gamma_{ak}$ unchanged.
\end{lemma}

Where some $n_k=0$, the rate \eqref{eq:hybrid} is undefined, and we take \eqref{eq:reduced} as the payoff, its limit as the populations of those shells tend to zero.

The finite-population term therefore increases operator $a$'s own margin by $\kappa_a\lvert\beta_k\rvert$ per satellite, resulting in the shifted margin $\tilde m_{ak}$, while leaving every rival's payoff unchanged. Because $\beta_k$ appears only in this margin adjustment, all conditions in this section are evaluated using the plateau matrix alone.

With a block-diagonal $\Lbar$, the equivalent payoff \eqref{eq:reduced} is a sum of terms, each involving the deployments of a single block. If each feasible set is a product across blocks, as is the case with per-shell capacities and no budget spanning multiple blocks, then each operator's problem separates into independent block-level problems. Consequently, a profile is a Nash equilibrium if and only if its restriction to each cluster and each isolated shell is an equilibrium of that block's game. Welfare is the sum of block-level welfare, so the welfare cost of decentralised operation can be attributed to each cluster and each isolated shell. The structural results below therefore apply to the full game on a cluster-by-cluster basis.

The equivalent game \eqref{eq:reduced} is quadratic, and its interaction matrix is symmetric, as the conjunction rate between two shells is independent of their order. Games of this form admit a potential, a single function of the entire profile whose maximisers are equilibria \citep{monderer1996potential}. Concavity of individual payoffs is not required for existence; moreover, in a strongly coupled pair, as defined below, the payoffs are not concave.

\begin{proposition}[Weighted potential, existence and uniqueness]
\label{prop:potential}
Define
\begin{equation}
\label{eq:potential}
Q(\nn)=\sum_a \frac{1}{\kappa_a}\sum_k
   \Big(\tilde m_{ak}\,n_{ak}-\tfrac12\,\gamma_{ak}\,n_{ak}^2\Big)
 -\tfrac12\sum_{k,k'}\Lbar_{kk'}\,n_k\,n_{k'}
 -\tfrac12\sum_a\sum_{k,k'}\Lbar_{kk'}\,n_{ak}\,n_{ak'} .
\end{equation}
\begin{enumerate}
\item[(i)] $\partial\Pi_a/\partial n_{ak}=\kappa_a\,\partial Q/\partial n_{ak}$ for every $a$ and $k$, so the equivalent game \eqref{eq:reduced} is a weighted potential game with weights $\kappa_a$.
\item[(ii)] $Q$ attains its maximum over $X$, and every maximiser of $Q$ over $X$ is a Nash equilibrium. An equilibrium therefore exists for every plateau matrix with nonnegative entries and a positive diagonal and for all feasible sets of the form of Section~\ref{sec:primitives}.
\item[(iii)] If every feasible set is a product across blocks, then on an isolated shell, and on a coupled pair $\{k,k'\}$ with $\Lzero_{kk'}<\sqrt{\alpha_k\alpha_{k'}}$, the equilibrium is unique and is the unique solution of the conditions \eqref{eq:mcp} restricted to that block.
\end{enumerate}
\end{proposition}

Existence requires neither bounds on the cross-rates nor bounds on the fleets. The geometric-mean condition in (iii) is equivalent to the relevant block of $\Lbar$ being positive definite. Under this condition, each operator's payoff is concave over the pair, and an operator may deploy on both shells.

At equilibrium, operators undervalue conjunctions between their satellites and those of other operators. Each operator bears only its own share of such a conjunction, half of its total cost, whereas it bears the full cost of a conjunction within its own fleet. With a common cost per conjunction, $\kappa_a=\kappa$, the weighted potential $Q$ and total surplus satisfy
\begin{equation*}
\kappa\,Q(\nn)=W(\nn)+\frac{\kappa}{2}\sum_{a\neq b}\sum_{k,k'}\Lbar_{kk'}\,n_{ak}\,n_{bk'} .
\end{equation*}
The last term represents half the cost of conjunctions between satellites of different operators. Maximising $Q$ is therefore equivalent to maximising total surplus with these conjunctions weighted at half their cost. The other half, borne by the other operator, is the source of the welfare cost of decentralised operation.

Proposition~\ref{prop:potential}(iii) leaves open the case of a pair of shells whose cross-rate exceeds the geometric mean of its own-rates, such that conjunctions between its two shells occur more frequently than those within them. We refer to such a pair as strongly coupled. In this case, the block of $\Lbar$ is indefinite, the payoffs are nonconcave, and the equilibrium may not be unique. The following result characterises the shells on which each operator deploys for such a pair.

\begin{proposition}[Occupancy of strongly coupled shells]
\label{prop:occupancy}
Let $\{k,k'\}$ be a coupled pair with $\Lzero_{kk'}>\sqrt{\alpha_k\alpha_{k'}}$, let $\gamma_{ak}=\gamma_{ak'}=0$ for every operator, and let the feasible sets constrain the deployments on the pair by nonnegativity alone.
\begin{enumerate}
\item[(i)] At every Nash equilibrium, $n_{ak}\,n_{ak'}=0$ for every operator $a$, that is, each operator deploys on at most one of the shells $k$ and $k'$.
\item[(ii)] If $\alpha_{k'}\tilde m_{ak}>\Lzero_{kk'}\tilde m_{ak'}$, then $n_{ak'}=0$ at every equilibrium. If $\alpha_{k}\tilde m_{ak'}>\Lzero_{kk'}\tilde m_{ak}$, then $n_{ak}=0$ at every equilibrium.
\item[(iii)] If every operator satisfies the first inequality in (ii), the equilibrium on the pair is unique and $n_{k'}=0$.
\item[(iv)] Under a common conjunction cost $\kappa_a=\kappa$, every coordinated allocation satisfies $n_k\,n_{k'}=0$.
\end{enumerate}
\end{proposition}

For such a pair, each operator concentrates its fleet in a single shell, as distributing it across both shells would expose its satellites to the more frequent conjunctions between them. The shell is determined by the operator's margin ratio $\rho_a=\tilde m_{ak}/\tilde m_{ak'}$ when that ratio lies outside the interval from $\alpha_k/\Lzero_{kk'}$ to $\Lzero_{kk'}/\alpha_{k'}$. Within this interval, the shell depends on the deployments of the other operators, and multiple equilibria may exist. When the operators share the same cost per conjunction, every coordinated allocation uses a single shell of the pair, so an equilibrium in which the operators occupy different shells is inefficient. Furthermore, under demand saturation, operator $a$'s own Hessian for the pair is $-(2\kappa_a L+\mathrm{diag}(\gamma_{ak},\gamma_{ak'}))$, where $L$ denotes the block of $\Lbar$. The argument in part (i) applies without modification whenever this matrix is indefinite; therefore, each operator continues to use at most one shell.

\section{Equilibrium and welfare on the calibrated instance}
\label{sec:study}

We now apply the framework to the calibrated catalogue, using two operators whose economic parameters are specified below. We determine which shells the two operators share, where the welfare cost of decentralised operation arises, whether both operators would gain from coordination, and how this cost changes as more operators deploy.

\subsection{The instance}
\label{sec:instance}

The catalogue and its calibrated rates are presented in Table~\ref{tab:calib}. We consider two operators, a setting in which each equilibrium can be traced to the operators' margins. The operators represent two principal commercial uses of LEO, broadband communications (operator $A$) and Earth observation (operator $B$). Each operator is characterised by its revenue and cost per satellite-year on each shell, expressed in millions of euros (Table~\ref{tab:margins}). The cost of a satellite, comprising its construction and launch costs amortised over its operational life, is common to both operators and increases with altitude, as launch and end-of-life disposal become more expensive at higher orbits. The revenues are representative of the services provided by these two archetypes. Operator $A$ earns its highest margins on shells~1 and~2, the orbits of the largest broadband constellation, while operator $B$ earns its highest margin on shell~3, an orbit used by Earth-observation missions. Each operator also earns a higher margin on one isolated shell, operator $A$ on shell~5 and operator $B$ on shell~6, so these shells provide a reference in which no conjunctions occur between the two fleets. Both operators have positive margins on all four shells in the coupled clusters, giving each an incentive to deploy in both clusters, where its conjunction costs depend on the other operator's deployment. Within the strongly coupled cluster~II, both operators earn lower margins on shell~4, a near-polar orbit used by communications constellations, than on shell~3; consequently, both prefer shell~3. The instance imposes no budget or capacity constraints; therefore, each operator may deploy any nonnegative number of satellites on every shell, and allocations are determined solely by margins and conjunction costs.

\begin{table}[htbp]
\centering
\caption{Revenues $r_{ak}$, costs $c_{ak}$, and net margins $m_{ak}=r_{ak}-c_{ak}$ of the two operators, in millions of euros per satellite-year. Costs are common to the two operators.}
\label{tab:margins}
\begin{tabular}{lcccccc}
\toprule
 & shell 1 & shell 2 & shell 3 & shell 4 & shell 5 & shell 6 \\
\midrule
revenue, Operator $A$ & 2.50 & 1.90 & 1.55 & 1.00 & 1.80 & 0.50 \\
revenue, Operator $B$ & 1.75 & 1.70 & 2.30 & 1.40 & 0.80 & 2.20 \\
cost & 0.30 & 0.30 & 0.40 & 0.40 & 0.60 & 0.70 \\
\midrule
margin, Operator $A$ & 2.20 & 1.60 & 1.15 & 0.60 & 1.20 & $-0.20$ \\
margin, Operator $B$ & 1.45 & 1.40 & 1.90 & 1.00 & 0.20 & 1.50 \\
\bottomrule
\end{tabular}
\end{table}

For the cost per conjunction, we assume $\kappa=0.001$ million euros, or approximately 1,000 euros for each satellite involved in a conjunction at the 10~km threshold. This figure aggregates the screening, avoidance, and collision-risk costs. The demand-saturation coefficient is set to $\gamma_{ak}=r_{ak}/1000$, so that an operator's marginal revenue on a shell falls to zero when its fleet there reaches 1,000 satellites. We report results for both the congestion-only benchmark $\gamma=0$ and under demand saturation at this scale. Every populated shell in the equilibria and coordinated allocations of the baseline instance falls within the calibrated population range.

We compute the equilibrium by solving the mixed complementarity problem \eqref{eq:mcp}, formulated in JuMP \citep{lubin2023jump}, using the PATH solver \citep{dirkse1995path}. For isolated shells and pairs with a positive definite block, a solution is an equilibrium by Proposition~\ref{prop:potential}(iii). For a strongly coupled pair, stationary points need not be equilibria; a solution is accepted as an equilibrium only if no operator can increase its payoff by deviating within its feasible set. To identify additional equilibria, we repeat the computation using different assignments of operators to the shells of such pairs. We compute the coordinated allocation by solving the quadratic program \eqref{eq:social} with the Clarabel interior-point solver \citep{goulart2024clarabel}. For a strongly coupled pair, we solve the program once with the deployments on each shell set to zero in turn, yielding the coordinated allocation at constant marginal revenue by Proposition~\ref{prop:occupancy}(iv). Under demand saturation, the coordinated allocation for each pair is verified on every face of the nonnegative orthant of deployments on that pair. When multiple equilibria exist, we report the equilibrium that maximises the potential $Q$.

\subsection{Occupancy of the crossing shells}
\label{sec:regime}

We first identify the shells on which each operator deploys in the two coupled clusters, since conjunctions between the two fleets occur on shared shells and between crossing shells occupied by different operators. At equilibrium, the operators share shell~2 in cluster~I and shell~3 in cluster~II. No satellites are deployed on shell~4, although both operators earn positive margins there. In cluster~I, the cross-rate is below the geometric mean of the own-rates (Table~\ref{tab:calib}); therefore, Proposition~\ref{prop:potential}(iii) implies that the equilibrium in this cluster is unique, with operator $A$ deploying on both shells and operator $B$ deploying only on shell~2. Cluster~II is strongly coupled, and each operator's margin ratio $\tilde m_{a3}/\tilde m_{a4}$ is 1.88, exceeding the threshold $\Lzero_{34}/\alpha_4=1.58$. Proposition~\ref{prop:occupancy}(iii) therefore implies that both operators concentrate their fleets on shell~3. Each isolated shell is occupied by a single operator, operator $A$ on shell~5 and operator $B$ on shell~6. Accordingly, at the congestion-only benchmark, the game has a unique equilibrium, and neither the deployments nor the welfare cost depends on which equilibrium the operators reach.

\label{sec:occupancymap}
Since shell~4 remains empty despite both operators earning positive margins on it, whether a shell is used may depend on the shells it crosses and the operators occupying them, in addition to its own margins. More generally, the shell occupied by each operator within a pair of strongly coupled shells depends on the operators' margins. To examine this relationship, we solve the game on cluster~II across a grid of the two margin ratios, each varying from one quarter to four, using the congestion-only benchmark, and calculate every equilibrium at each grid point.\footnote{The margins of both operators on the two shells are held at a common overall level, so that only the ratios vary.}

Each operator's choice between the two shells depends on the ratio of its margins on them, that is, on how much more it earns per satellite on one shell than on the other. Occupancy is therefore determined by the position of each margin ratio relative to the thresholds of 0.59 and 1.58 specified in Proposition~\ref{prop:occupancy}(ii), which depend on the conjunction rates. When both ratios exceed 1.58, both operators deploy on shell~3; when both are below 0.59, both deploy on shell~4. When the operators favour different shells beyond these thresholds, they divide the two shells between them. Multiple equilibria occur only at grid points where a margin ratio is between the two thresholds, and at about 7 \% of these points. In these cases, the margins do not determine which shell each operator occupies, and the equilibrium reached may depend on factors outside the static game, such as the order in which the operators deploy. The greatest losses occur when the two shells are divided between the operators.

\begin{figure}[htbp]
\centering
\includegraphics[width=\linewidth]{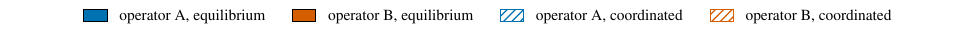}\\[2pt]
\includegraphics[width=\linewidth]{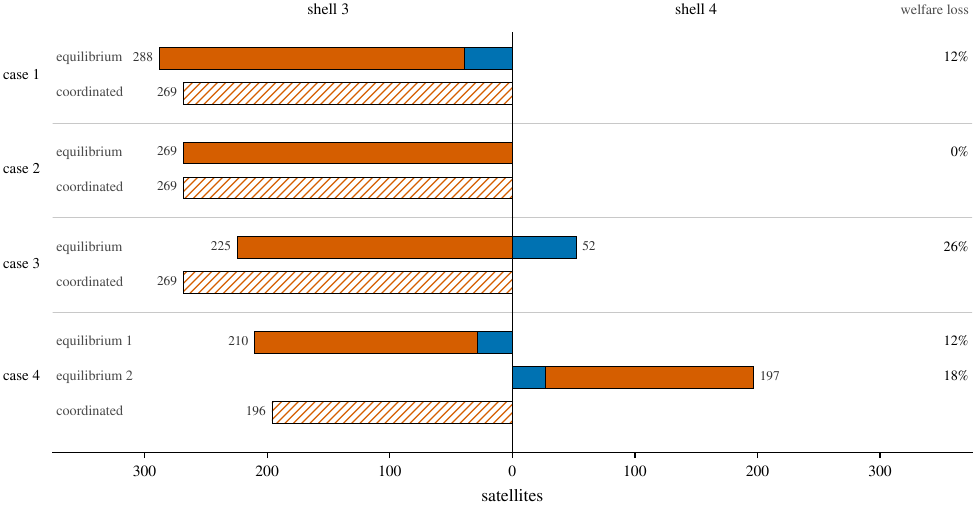}
\caption{Deployments on cluster~II in the four margin cases, at the congestion-only benchmark. Shell~3 lies to the left of the axis and shell~4 to the right, and the right column gives the welfare loss on shells~3 and~4, in percent of their coordinated welfare.}
\label{fig:occupancy}
\end{figure}

To illustrate these outcomes, Figure~\ref{fig:occupancy} presents four cases derived from the margins in Table~\ref{tab:margins}. In case~1, given these margins, both operators deploy on shell~3. In case~2, operator $A$'s margins for the two shells are interchanged, causing $A$ to favour shell~4. Operator $B$ has the highest margin on these shells, and its fleet deployed on shell~3 increases $A$'s conjunction cost on both shells beyond $A$'s margins. Consequently, operator $A$ deploys on neither shell, and the equilibrium coincides with the coordinated allocation. In case~3, $A$'s margin on shell~4 is further increased by half; $A$ then deploys on shell~4, and the two shells are divided between the operators, resulting in the largest loss among the four cases. In case~4, each operator's margins for the two shells are set to their geometric mean in Table~\ref{tab:margins}, leaving neither operator with a preference for either shell. The operators share shell~3 in one equilibrium and shell~4 in the other, and the resulting loss depends on which equilibrium is reached.

\subsection{The cost of decentralised operation}
\label{sec:baseline}

\begin{figure}[htbp]
\centering
\includegraphics[width=\linewidth]{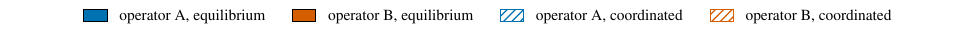}\\[2pt]
\begin{subfigure}[b]{0.49\linewidth}\includegraphics[width=\linewidth]{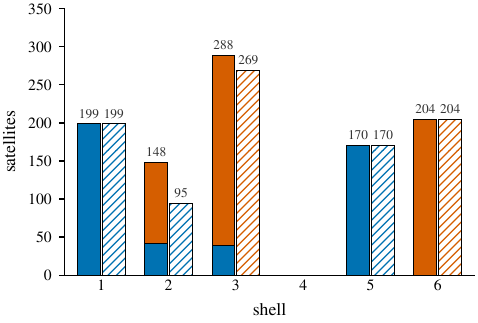}\caption{}\end{subfigure}\hfill
\begin{subfigure}[b]{0.49\linewidth}\includegraphics[width=\linewidth]{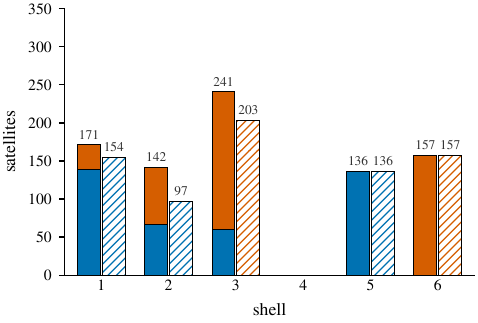}\caption{}\end{subfigure}
\caption{Deployments per shell at the equilibrium (filled bars) and the coordinated allocation (hatched bars), at the congestion-only benchmark (a) and under demand saturation (b).}
\label{fig:allocations}
\end{figure}

We next assess the welfare cost of decentralised operation by comparing the equilibrium outcome with the coordinated allocation. Table~\ref{tab:baseline} reports welfare, payoffs, total fleet sizes, and the number of conjunctions under both allocations, while Figure~\ref{fig:allocations} illustrates deployments on each shell. At the congestion-only benchmark, where $\gamma=0$, equilibrium welfare is €749.2 million per year, compared with €812.2 million under coordination. This difference amounts to €63.0 million, or 7.8 \% of coordinated welfare. Operators deploy 1009 satellites in equilibrium, compared with 937 under the coordinated allocation, and generate 464\,190 conjunctions per year, compared with 396\,929, because each operator does not internalise the conjunction costs it imposes on the other.

\begin{table}[htbp]
\centering
\caption{Welfare, payoffs, total fleet, and conjunctions per year at the equilibrium and the coordinated allocation. Welfare and payoffs in millions of euros per year.}
\label{tab:baseline}
\begin{tabular}{llrrrrr}
\toprule
case & allocation & $W$ & $\Pi_A$ & $\Pi_B$ & fleet & conjunctions \\
\midrule
congestion-only & equilibrium & 749.2 & 330.5 & 418.6 & 1009 & 464\,190 \\
         & coordinated & 812.2 & 400.6 & 411.6 & 937 & 396\,929 \\
\midrule
demand saturation & equilibrium & 588.2 & 272.8 & 315.5 & 847 & 333\,163 \\
           & coordinated & 646.1 & 332.6 & 313.5 & 748 & 250\,591 \\
\bottomrule
\end{tabular}
\end{table}

The planner separates the operators by mission, allocating cluster~I and shell~5 to operator $A$, and shells~3 and~6 to operator $B$. This arrangement ensures that no conjunction involves satellites operated by different operators. At equilibrium, the two operators share shells~2 and~3. The isolated shells, each managed by a single operator whose first-order condition coincides with the planner's, have the same population under both allocations. Consequently, the entire gap arises from the two coupled clusters: 51 \% on cluster~I and 49 \% on cluster~II. This suggests that, in this instance, coordination is valuable only on clusters in which both operators deploy.

However, the coordinated allocation does not constitute a Pareto improvement because, relative to the equilibrium, operator $A$ gains €70.1 million per year, whereas operator $B$ incurs a loss of €7.0 million per year. Accordingly, operator $B$ would accept the coordinated allocation only if compensated by a transfer of at least this amount, which is approximately one-tenth of the welfare gain. Without such a transfer, coordination is unlikely to result from a voluntary agreement between the operators.

Under demand saturation, equilibrium welfare declines to €588.2 million per year, while coordinated welfare falls to €646.1 million. The gap rises to 9.0 \% of coordinated welfare. The planner again assigns the operators according to their respective missions, and shell~4 remains unoccupied under both allocations. The only change in occupancy is that operator $B$ also deploys on shell~1 at equilibrium. The gap is divided between cluster~I (56 \%) and cluster~II (44 \%), and the transfer required from operator $A$ to operator $B$ decreases to €2.0 million.

\subsection{The welfare cost and the number of operators}
\label{sec:nsweep}

Since the welfare loss arises on shells shared by operators, we next examine how it changes as more operators contest each shell. Under the congestion-only benchmark, we solve the game for $N=2,4,\dots,10$ operators, with equal numbers of type $A$ operators, whose margins match those of operator $A$, and type $B$ operators, whose margins match those of operator $B$. The coordinated allocation remains unchanged as $N$ varies, since the planner assigns each shell to operators of the type with the highest margin on that shell.

\begin{figure}[htbp]
\centering
\begin{subfigure}[b]{0.40\linewidth}\includegraphics[width=\linewidth]{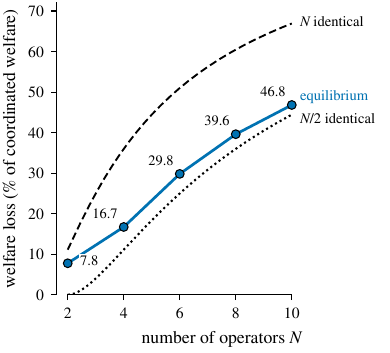}\caption{}\end{subfigure}\hfill
\begin{subfigure}[b]{0.58\linewidth}\includegraphics[width=\linewidth]{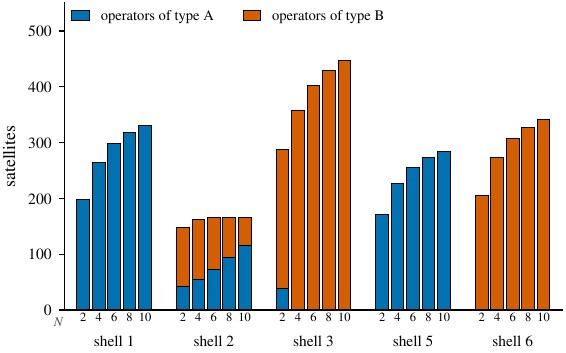}\caption{}\end{subfigure}
\caption{The welfare cost and the number of operators, with equal numbers of operators of each type. (a) Welfare loss of the computed equilibria, with the loss $((N-1)/(N+1))^2$ on a single shell shared by $N$ identical operators, evaluated for all the operators and for the operators of one type. (b) Deployments of each type on each occupied shell, for $N=2,4,\dots,10$. Shell~4 is empty throughout.}
\label{fig:nsweep}
\end{figure}

The gap increases from 7.8 \% of coordinated welfare with two operators to 46.8 \% with ten operators (Figure~\ref{fig:nsweep}a). Starting at $N=4$, type $A$ operators, whose margin on shell~3 is lower, no longer deploy on that shell (Figure~\ref{fig:nsweep}b), and every shell except shell~2 is thereafter contested by operators of a single type. The gap therefore remains below the loss on a single shell shared by all $N$ operators and, as $N$ increases, approaches the loss on a shell shared by operators of one type (Figure~\ref{fig:nsweep}a). The remaining difference arises on cluster~I, where operators of both types continue to share shell~2. These results suggest that the cost of decentralised operation depends on the number of operators contesting each shell, and that adding operators with different missions increases this cost less than adding identical operators.

\subsection{Sensitivity}
\label{sec:sensitivity}

\begin{figure}[htbp]
\centering
\begin{subfigure}[b]{0.49\linewidth}\includegraphics[width=\linewidth]{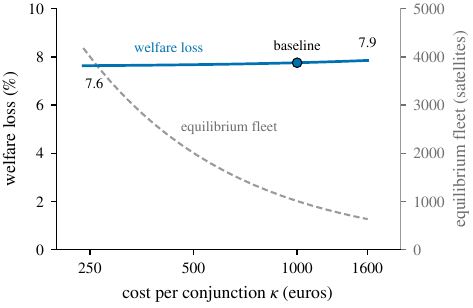}\caption{}\end{subfigure}\hfill
\begin{subfigure}[b]{0.49\linewidth}\includegraphics[width=\linewidth]{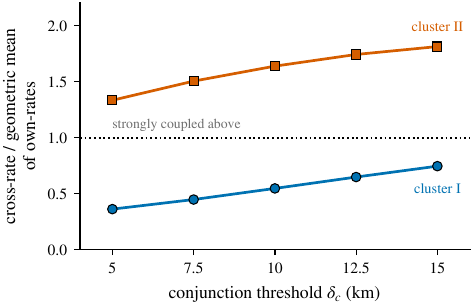}\caption{}\end{subfigure}\\[4pt]
\begin{subfigure}[b]{0.49\linewidth}\includegraphics[width=\linewidth]{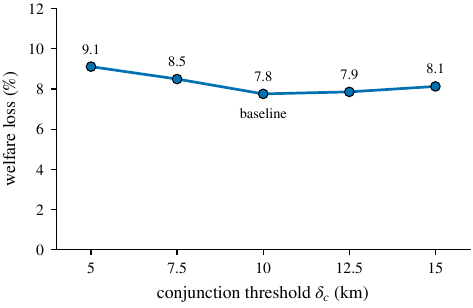}\caption{}\end{subfigure}\hfill
\begin{subfigure}[b]{0.49\linewidth}\includegraphics[width=\linewidth]{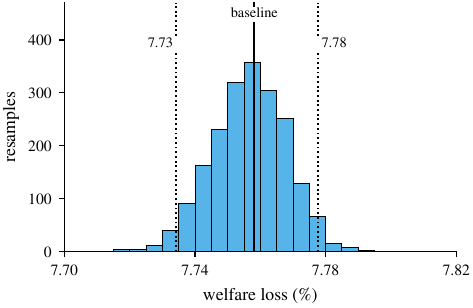}\caption{}\end{subfigure}
\caption{Sensitivity of the instance. (a) Welfare loss and equilibrium fleet against the cost per conjunction. (b) Ratio of the cross-rate to the geometric mean of the own-rates of each cluster against the conjunction threshold. (c) Welfare loss against the conjunction threshold. (d) Welfare loss over 2000 resamples of the calibration runs, with its 95 \% interval. Welfare losses in percent of coordinated welfare.}
\label{fig:sensitivity}
\end{figure}

The occupancy and welfare costs reported above are computed using a single value for each of three inputs that are not directly observed. The cost per conjunction, $\kappa$, aggregates the screening, avoidance, and collision-risk costs into a single value per satellite involved in a conjunction. The conjunction threshold, $\delta_c$, is a screening convention, and the conjunction-rate function is fitted to a finite number of simulation runs. We vary each input separately and recompute the equilibrium and coordinated allocation (Figure~\ref{fig:sensitivity}).

The size of the fleets depends on the cost per conjunction, whereas the relative welfare cost varies little with this parameter. For costs ranging from 240 to 1600 euros per satellite involved in a conjunction, the range over which the population of every occupied shell remains within the calibrated population range, the equilibrium fleet size decreases approximately in proportion to $1/\kappa$ (Figure~\ref{fig:sensitivity}a). Over the same range, the welfare cost varies from 7.6 to 7.9 \% of coordinated welfare. At equilibrium, each operator deploys in the same shells as in the baseline, and the same shells are populated in the coordinated allocation. Both properties follow from the form of the payoff.
In the congestion-only benchmark, ignoring the margin shifts $\kappa|\beta_k|$, fleet sizes scale inversely with the cost per conjunction. This holds both at equilibrium and under coordination, so the occupied shells and relative welfare cost remain unchanged.
 
The relative welfare cost therefore depends on $\kappa$ only through these shifts, which are small relative to the margins in Table~\ref{tab:margins}. Consequently, it can be evaluated for a catalogue without precisely estimating the cost per conjunction.

The conjunction threshold determines which close approaches are classified as conjunctions. Both the plateau own-rates and the cross-rates increase as the threshold rises. We refit the conjunction-rate function at each threshold recorded in the simulations, ranging from 5 to 15~km. At every threshold, cluster~II's cross-rate exceeds the geometric mean of its own-rates, whereas cluster~I's cross-rate falls below it (Figure~\ref{fig:sensitivity}b). The occupancy results of Proposition~\ref{prop:occupancy} therefore apply to the same cluster at every threshold, and no operator deploys on shell~4 at any threshold. The welfare cost ranges from 7.8 to 9.1 \% (Figure~\ref{fig:sensitivity}c), indicating that the threshold affects the magnitude of the welfare cost more than the cost per conjunction does.

Finally, we propagate 2000 resamples of the calibration runs through the conjunction-rate function and both allocations. The 95 \% interval for the welfare cost is 7.73 to 7.78 \% (Figure~\ref{fig:sensitivity}d), and in every resample, cluster~II is strongly coupled, with no operator deploying on shell~4. With 20 runs at each calibrated population, the instance's welfare cost is therefore determined to within a few hundredths of a percentage point.

None of the three inputs changes the classification of the two clusters, and no operator deploys on shell~4 under any of them. Varying the cost per conjunction and resampling the calibration change the welfare cost by less than 0.5 percentage points, while varying the conjunction threshold changes it by less than 1.5 percentage points.

\section{Conclusion}
\label{sec:conclusion}

As satellite constellations expand, conjunctions among satellites operated by different entities become increasingly frequent. Each conjunction imposes screening costs, may necessitate avoidance manoeuvres, and leaves operators exposed to residual collision risk. Operators generally make deployment decisions independently, with limited coordination regarding the sharing of orbital shells. Consequently, the resulting allocation may differ from the allocation a planner coordinating all operators would select. This paper examines how competing operators deploy their satellites across shells and which shells they share, the magnitude of the welfare costs associated with uncoordinated deployment and where they arise, and how these costs change as the number of operators increases.

To address these questions, we propose a game-theoretic framework in which operators determine the number of satellites to deploy in each of a set of orbital shells. Each operator's payoff depends on the deployments of all operators through conjunction rates within individual shells and between crossing shells. We model these rates with a conjunction-rate function of the shell populations, calibrated and validated using simulations from \texttt{cascade}, a high-fidelity orbital-conjunction simulator.

We demonstrate that, under the proposed function, the game is equivalent to a linear-quadratic potential game. On this basis, we establish the existence of an equilibrium, derive conditions for its uniqueness, and characterise the shells occupied by each operator on a pair of crossing shells. When the cost per conjunction is common across operators, the game's potential function, whose maximisers are equilibria, differs from total surplus only in that conjunctions between satellites belonging to different operators are weighted at half their cost. The welfare cost of uncoordinated deployment arises from this difference. We define a pair of crossing shells as strongly coupled when conjunctions between the two shells occur more frequently than conjunctions within either shell. When marginal revenue is constant, each operator then concentrates its fleet in a single shell within such a pair, and multiple equilibria may exist.

We illustrate the framework on a case study of six shells at the altitudes and inclinations of currently filed constellations, with two operators modelled on the economic archetypes of commercial constellations. In the cases examined, a filed shell that both operators would occupy in isolation may remain unoccupied because of its conjunctions with a crossing shell occupied by the operators. Whether a filed shell is used therefore depends on the shells it crosses, and in some cases the shell occupied by each operator may also depend on which equilibrium is reached. The welfare cost of uncoordinated deployment arises across pairs of crossing shells, where the operators share shells that a planner would assign to a single operator. In the baseline case, this cost amounts to 7.8 \% of coordinated welfare under constant marginal revenue. We also show that the coordinated allocation is not a Pareto improvement, suggesting that coordination would be difficult to achieve without transfers between operators or an authority to assign shells. Furthermore, the value of coordination increases with the number of operators contesting each shell. These findings hold across the conjunction costs, conjunction thresholds, and calibration resamples examined.

Beyond the instances studied, the framework can be applied to analyse the use of any set of shells, including filed or proposed shells that have not yet been populated. Once the conjunction-rate function has been calibrated for these shells, equilibrium deployments, the shells shared by operators, the welfare cost of uncoordinated deployment, and the transfers required for coordination can be calculated for any number of operators, given their margins and constraints. Economic and policy questions can then be analysed, including the value coordination would generate for a given set of shells, which operators would gain or lose, and whether limiting the number of satellites in a shell would reduce the welfare cost of uncoordinated deployment.

Finally, we make several modelling choices to isolate the effect of conjunctions on the deployments of competing operators. The model is a static game spanning one year of operation, which separates shell allocation from the long-term accumulation of debris. Services are differentiated, so that operators affect one another only through conjunctions, and the welfare cost arises from conjunctions alone. Conjunction rates treat the satellites of a shell as uncoordinated in phase, as in kinetic models of the orbital environment. Future studies could relax these assumptions by modelling the evolution of the debris environment, a shared market among operators, and clusters involving more than two crossing shells, and by distinguishing the conjunctions within an operator's maintained constellation from those between operators. The framework could also be used to design shell assignments, limits on the number of satellites, or orbital-use fees.

\section*{Acknowledgements}

This work was carried out under ESA Cooperative Agreement No.~4000150853/25/NL/GLC with CentraleSup\'elec Engineering School, Universit\'e Paris-Saclay, France. This work was supported by the \emph{Agence Nationale de la Recherche (ANR)}, France, under the project \textbf{ANR-23-CE10-0006} (Resilient and Sustainable Planning and Management of Future Space Industry Infrastructure with On-Orbit Servicing) for which Prof. Adam Abdin is the principal investigator.

\section*{Declaration of competing interest}

The authors declare that they have no known competing financial interests or personal relationships that could have appeared to influence the work reported in this paper.

\appendix

\section{Proofs}
\label{app:proofs}

\begin{proof}[Proof of Lemma~\ref{lem:reduction}]
The private value in \eqref{eq:payoff} does not involve $\Lambda$, so it is enough to reduce the interaction term $L_a(\nn)=\sum_{k,k'}\Lambda_{kk'}(n_k,n_{k'})\,n_{ak}\,n_{k'}$. Where $n_k>0$, each diagonal term is affine in the population,
\[
\Lambda_{kk}(n_k)\,n_{ak}\,n_k
=\Big(\alpha_k+\frac{\beta_k}{n_k}\Big)n_{ak}\,n_k
=\alpha_k\,n_{ak}\,n_k+\beta_k\,n_{ak},
\]
and each off-diagonal term has the constant rate $\Lzero_{kk'}$. Summing and using $\Lbar_{kk}=\alpha_k$ and $\Lbar_{kk'}=\Lzero_{kk'}$ gives
\[
L_a(\nn)=\sum_{k,k'}\Lbar_{kk'}\,n_{ak}\,n_{k'}+\sum_k\beta_k\,n_{ak}.
\]
The second sum is linear in operator $a$'s own deployment and does not involve its rivals. Substituting into \eqref{eq:payoff} and absorbing $-\kappa_a\beta_k\,n_{ak}$ into the margin gives \eqref{eq:reduced}, with $\tilde m_{ak}=m_{ak}-\kappa_a\beta_k=m_{ak}+\kappa_a\lvert\beta_k\rvert$ because $\beta_k\le 0$. The two forms therefore agree wherever the rate \eqref{eq:hybrid} is defined. Where some $n_k=0$, the rate is undefined. The payoff \eqref{eq:reduced} is continuous and equals \eqref{eq:payoff} whenever all populations are positive, so it gives the limit of the payoff on the boundary, and we adopt it there.
\end{proof}

\begin{proof}[Proof of Proposition~\ref{prop:potential}]
Part (i). Fix an operator $a$ and write $n_{-a,k}=\sum_{b\ne a}n_{bk}$, so that $n_k=n_{ak}+n_{-a,k}$. In \eqref{eq:potential}, expanding $-\tfrac12\sum_{k,k'}\Lbar_{kk'}\,n_k\,n_{k'}$ and using the symmetry of $\Lbar$, the terms that vary with $n_a$ are
\[
-\tfrac12\sum_{k,k'}\Lbar_{kk'}\,n_{ak}\,n_{ak'}-\sum_{k,k'}\Lbar_{kk'}\,n_{ak}\,n_{-a,k'},
\]
and the sum $-\tfrac12\sum_b\sum_{k,k'}\Lbar_{kk'}\,n_{bk}\,n_{bk'}$ contributes a further $-\tfrac12\sum_{k,k'}\Lbar_{kk'}\,n_{ak}\,n_{ak'}$. Together with the private part of \eqref{eq:potential}, these give
\[
\kappa_a\,Q(\nn)=\sum_{k}\Big(\tilde m_{ak}\,n_{ak}-\tfrac12\,\gamma_{ak}\,n_{ak}^2\Big)-\kappa_a\sum_{k,k'}\Lbar_{kk'}\,n_{ak}\,n_{k'}+c_a(n_{-a})=\Pi_a(\nn)+c_a(n_{-a}),
\]
where $c_a$ collects every term independent of $n_a$. Differentiation gives $\partial\Pi_a/\partial n_{ak}=\kappa_a\,\partial Q/\partial n_{ak}$ for every $a$ and $k$.

Part (ii). Let $\alpha_{\min}=\min_k\alpha_k>0$. Since $X$ is contained in the nonnegative orthant and $\Lbar$ has nonnegative entries, $\sum_{k,k'}\Lbar_{kk'}n_kn_{k'}\ge0$ and $\sum_{k,k'}\Lbar_{kk'}n_{ak}n_{ak'}\ge\alpha_{\min}\lVert n_a\rVert^2$ for every operator. Since $\gamma_{ak}\ge0$, the private part of \eqref{eq:potential} is at most $c\,\lVert\nn\rVert$ for a constant $c$. Hence $Q(\nn)\le c\,\lVert\nn\rVert-\tfrac12\alpha_{\min}\lVert\nn\rVert^2$, and since $0\in X$, the set of profiles in $X$ with $Q(\nn)\ge Q(0)=0$ is closed, bounded and nonempty. The continuous function $Q$ therefore attains its maximum over $X$ at some $\nn^\star$. Since $X$ is a product, $(n_a,n_{-a}^\star)\in X$ for every operator $a$ and every $n_a\in X_a$, so $Q(n_a,n_{-a}^\star)\le Q(\nn^\star)$. By (i), $\Pi_a(\,\cdot\,,n_{-a}^\star)=\kappa_a\,Q(\,\cdot\,,n_{-a}^\star)-c_a(n_{-a}^\star)$ with $\kappa_a>0$, so no deviation raises $\Pi_a$, and $\nn^\star$ is a Nash equilibrium.

Part (iii). By the block separation of Section~\ref{sec:structure}, it suffices to consider the game on one block, an isolated shell or a coupled pair with $\alpha_k\alpha_{k'}>(\Lzero_{kk'})^2$. In both cases the block $\Lbar_{\mathrm{cl}}$ of $\Lbar$ is positive definite. In the stacked deployments of the block, the Hessian of $Q$ is $-(\mathbf 1\mathbf 1^{\!\top}+I)\otimes\Lbar_{\mathrm{cl}}-\mathrm{diag}(\gamma_{ak}/\kappa_a)$. It is negative definite because $\mathbf 1\mathbf 1^{\!\top}+I$ and $\Lbar_{\mathrm{cl}}$ are positive definite, so $Q$ is strictly concave on the block. The constraints are affine, so every equilibrium satisfies \eqref{eq:mcp}. By (i), these conditions, with the multipliers $\mu_a$ divided by $\kappa_a$, are the optimality conditions for the maximisation of $Q$ over the block, and since $Q$ is strictly concave, they hold at exactly one point. The equilibrium on the block is therefore unique.
\end{proof}

\begin{proof}[Proof of Proposition~\ref{prop:occupancy}]
By block separation, we consider the game on the pair. Write $\ell=\Lzero_{kk'}$ and $L$ for the block of $\Lbar$. Since $\alpha_k\alpha_{k'}<\ell^2$, $L$ has a negative eigenvalue $\lambda_-$, and we write $w$ for an associated eigenvector.

Part (i). Suppose that at an equilibrium $n_{ak}>0$ and $n_{ak'}>0$. Moving the operator's deployments on the pair along $\pm t\,w$ is feasible for small $t$. Along this line, the operator's payoff has second derivative $-2\kappa_a w^{\!\top}Lw=-2\kappa_a\lambda_-\lVert w\rVert^2>0$, so it increases strictly in one of the two directions, and the deployments are not a best response.

Part (ii). Suppose that at an equilibrium $n_{ak'}>0$. On the pair, each operator maximises a quadratic subject to nonnegativity alone, so its first-order conditions hold at a best response,
\[
\tilde m_{ak'}=\kappa_a\bigl[\ell(n_k+n_{ak})+\alpha_{k'}(n_{k'}+n_{ak'})\bigr],
\qquad
\tilde m_{ak}\le\kappa_a\bigl[\alpha_k(n_k+n_{ak})+\ell(n_{k'}+n_{ak'})\bigr].
\]
With $r=n_k+n_{ak}\ge0$ and $s=n_{k'}+n_{ak'}>0$, the first condition gives $\tilde m_{ak'}>0$. If $\tilde m_{ak}\le0$, then $\alpha_{k'}\tilde m_{ak}\le0<\ell\,\tilde m_{ak'}$. Otherwise, dividing the two conditions gives
\[
\frac{\tilde m_{ak}}{\tilde m_{ak'}}\le\frac{\alpha_k r+\ell s}{\ell r+\alpha_{k'}s}.
\]
The derivative of the right side with respect to $r$ has the sign of $s(\alpha_k\alpha_{k'}-\ell^2)<0$, so the right side is at most its value $\ell/\alpha_{k'}$ at $r=0$. In both cases $\alpha_{k'}\tilde m_{ak}\le\ell\,\tilde m_{ak'}$, so the first inequality in (ii) excludes $n_{ak'}>0$. The second statement follows by exchanging $k$ and $k'$.

Part (iii). By (ii), every equilibrium has $n_{k'}=0$, and its restriction to shell $k$ is an equilibrium of the single-shell game on $k$. By Proposition~\ref{prop:potential}(iii), this game has exactly one equilibrium. An equilibrium on the pair exists by Proposition~\ref{prop:potential}(ii), so it is unique.

Part (iv). Under a common $\kappa$, welfare on the pair is $W=\sum_a\tilde m_a^{\!\top}n_a-\kappa\,x^{\!\top}Lx$, with $x$ the vector of the two shell populations. Suppose a coordinated allocation has $n_{ak}>0$ and $n_{bk'}>0$ for operators $a$ and $b$, possibly equal. Moving $n_{ak}$ by $t\,w_1$ and $n_{bk'}$ by $t\,w_2$ is feasible for small $|t|$ and changes the shell populations by $t\,w$. Along this line, $W$ has second derivative $-2\kappa\,w^{\!\top}Lw>0$, so welfare increases strictly in one direction, a contradiction.
\end{proof}

\section{Walker deployment strategy}
\label{app:walker}
This appendix sets out the geometry of the Walker designs that initialise the calibration. It characterises the designs that place pairs of satellites on intersecting trajectories by construction (creating conjunctions or collisions) under Keplerian dynamics, which an operator maintaining a constellation avoids.

\paragraph{Setting}
Consider a shell of $n$ satellites on circular orbits with common radius $r$ and inclination $i$, arranged in a Walker pattern with $p$ orbital planes, $s=n/p$ satellites per plane, and integer phasing factor $f$.
Satellite $(j,m)$, with $j=0,\dots,p-1$ and $m=0,\dots,s-1$, is assigned the RAAN and argument of latitude
\begin{equation}
\label{eq:walkerpattern}
\Omega_j=\Omega_0+j\,\frac{2\pi}{p},
\qquad
u_{j,m}=u_0+m\,\frac{2\pi}{s}
+jf\,\frac{2\pi}{n}.
\end{equation}

The analysis below assumes Keplerian dynamics. It carries over to $J_2$ for satellites that share the same \emph{mean} $a$, $e$ and $i$: their secular rates of nodal precession and of argument of latitude are then identical, so $J_2$ rotates the pattern rigidly and leaves $\Delta\Omega$ and $\Delta u$ unchanged. This is the case for a constellation injected in mean elements, and/or whose phasing is maintained by station-keeping, and the conditions below then hold throughout its operation. In the calibration of Section~\ref{sec:calibration}, the satellites are injected with equal osculating elements, which correspond to different mean semi-major axes. The phase relations below therefore hold at injection and are lost within days, while the layout of the planes persists. Other effects, such as injection errors, radiation pressure or differences in ballistic coefficient, also break this symmetry, but are excluded from this analysis.

\paragraph{The meeting condition}
Two circular orbits of equal radius and equal inclination whose nodes differ by $\Delta\Omega$ intersect at two antipodal points, and their satellites occupy such a point simultaneously if and only if
\begin{equation}
    F(\Delta u, \Delta \Omega)\;\equiv\;
\sin\tfrac{\Delta u}{2}\,\cos\tfrac{\Delta\Omega}{2}
+\cos i\,\cos\tfrac{\Delta u}{2}\,\sin\tfrac{\Delta\Omega}{2}\;=\;0,
    \label{eq:meeting}
\end{equation}
equivalently $\tan(\Delta u/2)=-\cos i\, \tan(\Delta\Omega/2)$. This is a relation of spherical trigonometry, obtained by applying Napier's analogies to the triangle formed by the two ascending nodes and the crossing point. No time variable appears, because the two satellites share mean motion, so $\Delta u$ is constant and \eqref{eq:meeting} is a property of the trajectory pair. In Walker terms, by \eqref{eq:walkerpattern}, writing $q=p\, \Delta m + f\, \Delta j$ for the integer that indexes the phase difference,
\begin{equation}
\label{eq:walkerdiff}
\Delta\Omega=\frac{2\pi\,\Delta j}{p},
\qquad
\Delta u=\frac{2\pi\,q}{n} .
\end{equation}

\paragraph{Degeneracies independent of inclination}

Condition \eqref{eq:meeting} holds for \emph{every} inclination only if its two terms vanish separately, hence for
\[
\sin(\Delta u/2)\cos(\Delta\Omega/2)=0
\quad\text{and}\quad
\cos(\Delta u/2)\sin(\Delta\Omega/2)=0.
\]
 This means that either $\Delta u =0$ and $\Delta \Omega=0$ or $\Delta u=\pi$ and $\Delta\Omega=\pi$. The former is the trivial case (e.g., the pair shares exactly the same orbit), while the latter is the only non-trivial, inclination-independent condition that survives.

\paragraph{The parity condition}
Translating $\Delta\Omega=\Delta u = \pi$ through \eqref{eq:walkerdiff}, the requirement
$\Delta\Omega=\pi$ gives $\Delta j=p/2+z' p$ and, since
$\Delta j\in\{1,\dots,p-1\}$, forces $\Delta j=p/2$ with $p$ even. The
requirement $\Delta u=\pi$ gives $2\pi q/n=\pi+2\pi z$ for some integer $z$,
that is $q\equiv n/2 \pmod{n}$. Substituting $q=p\,\Delta m+f\,p/2$ and
$n=ps$, and dividing by $p$,
\begin{equation}
\label{eq:parity}
2\,\Delta m \;=\; s-f+2z s ,\qquad z\in\mathbb Z .
\end{equation}
The left side is even, and $2zs$ is even, so \eqref{eq:parity} admits an integer solution if and only if $s-f$ is even. 

Hence, a Walker shell of $n$ circular satellites with $p$ planes, $s=n/p$ satellites per plane and phasing factor $f$ contains a family of pairs on permanently intersecting trajectories, at every inclination, if and only if $p$ is even and $s-f$ is even.
\paragraph{The miss-distance criterion}
The above condition characterises exact intersections. However, for spacecraft collision avoidance, practitioners are usually interested in conjunctions, that is, close approaches that happen within a certain threshold $\delta_c$. The operative criterion is therefore weaker. Writing $\Delta u^{\ast}=2\arctan\!\bigl(-\cos i\,\tan(\Delta\Omega/2)\bigr)$ for the phase difference that satisfies \eqref{eq:meeting} and $\varepsilon=\Delta u - \Delta u^{\ast}\in(-\pi,\pi]$, the closest approach can be approximated as
\begin{equation}
\label{eq:missdistance}
d \;\approx\; r\,\lvert\varepsilon\rvert\,
\sqrt{\,1-\sin^{2} i\,\sin^{2}\tfrac{\Delta\Omega}{2}\,},
\end{equation}
where $r$ is the orbital radius of the shell. The above formula can be derived by first linearising the miss distance, by writing the two satellites' positions as straight lines near the crossing point $P$.
Then, by observing that both satellites have the same speed (circular orbits at equal radii), and that the angle between their velocity vectors, $\theta$, can be written in terms of the inclination and their difference in RAAN, as $\cos(\theta/2)=\sqrt{1-\sin^2i\cdot\sin^2(\Delta\Omega/2)}$.
According to Eq.~\eqref{eq:missdistance}, a design is hence adverse whenever $\min d\le \delta_c$ over the $n-1$ classes of pairs, one for each nonzero phase difference $(\Delta j,\Delta m)$ relative to a given satellite. The parity condition is thus sufficient but not necessary, since a lattice can also fall within $\delta_c$ without satisfying it.
Any candidate design needs to first be screened against condition~\eqref{eq:missdistance}, over all the different classes, as any design that produces a minimum $d$ below $\delta_c$ would generate conjunctions by construction. 
In the calibration, the random perturbation of the phases moves every class away from the exact intersection, so that no drawn design places a pair on intersecting trajectories by construction.

\section{Kinetic limit of the own-rate}
\label{app:kinetic}

This appendix derives the limit \eqref{eq:kinetic}. Consider $n_k$ satellites distributed uniformly over a shell of volume $V_k$. For a specified unordered pair $(i,j)$, the mean encounter rate is approximated by
\begin{equation*}
\lambda_{ij}\simeq\frac{\sigma_c\left\langle v_{{\rm rel},k}\right\rangle}{V_k},
\end{equation*}
where $\sigma_c$ is the effective conjunction cross section and $\left\langle v_{{\rm rel},k}\right\rangle$ is the mean relative speed in shell $k$. As the conjunction threshold $\delta_c$ defines a circular encounter cross section, $\sigma_c=\pi\delta_c^2$. The total conjunction rate in the shell is obtained by summing over unordered satellite pairs,
\begin{equation*}
\sum_{i<j}\lambda_{ij}\simeq\binom{n_k}{2}\frac{\pi\delta_c^2\left\langle v_{{\rm rel},k}\right\rangle}{V_k}.
\end{equation*}
Consequently, under a kinetic model, the normalised own-rate, the diagonal element of the matrix $\Lambda$, has a finite limit,
\begin{equation*}
\lim_{n_k\rightarrow\infty} \Lambda_{kk}(n_k) \simeq \lim_{n_k\rightarrow\infty}\frac{1}{\binom{n_k}{2}}\sum_{i<j}\lambda_{ij}=\frac{\pi\delta_c^2\left\langle v_{{\rm rel},k}\right\rangle}{V_k}.
\end{equation*}

\bibliographystyle{unsrtnat}
\bibliography{refs}

\end{document}